\documentclass[aps,prd,onecolumn,11pt,notitlepage,tightenlines,amsmath,amssymb,nofootinbib]{revtex4-2}
\usepackage[T1]{fontenc}
\usepackage{lmodern,graphicx,booktabs,microtype}
\usepackage{placeins}
\usepackage[hidelinks]{hyperref}
\usepackage{needspace}
\hypersetup{pdftitle={The critical mass of the Schwinger model with staggered and Wilson fermions},pdfauthor={Takuya Okuda}}
\makeatletter
\newcommand{\papercontents}{%
  \begingroup
  \small
  \let\l@subsection\@gobbletwo
  \let\l@subsubsection\@gobbletwo
  \def\l@f@section{\addvspace{.42em}}%
  \tableofcontents
  \endgroup}
\makeatother

\begin{document}
\title{The critical mass of the Schwinger model with staggered and Wilson fermions}
\author{Takuya Okuda}
\affiliation{Graduate School of Arts and Sciences, University of Tokyo, Komaba, Meguro-ku, Tokyo 153-8902, Japan}
\date{December 24, 2026}
\begin{abstract}
The Schwinger model (quantum electrodynamics in two spacetime dimensions) develops a vacuum electric field above a critical fermion mass at topological angle \(\theta=\pi\). We determine the dependence of this mass on the lattice spacing \(a\) for Hamiltonian lattice discretizations with staggered and Wilson fermions. With staggered fermions, we measure the response of the critical mass to a weak interaction between neighboring densities. Its finite part fixes both the coefficient of \((ga)^4\ln(ga)\) for staggered fermions and that of \(ga\) after an additive mass subtraction for Wilson fermions, where \(g\) is the gauge coupling. We also derive the quadratic and double-logarithmic corrections for staggered fermions. A correlated continuum extrapolation of the staggered data gives \(\ m_{\rm c}/g=0.333\,557\,413\,12(16)\). The quoted fit uncertainty is conditional on the coefficient relations, the assigned numerical errors, and the fit procedure. This estimate agrees with previous determinations, whose quoted uncertainties range from \(4\times10^{-6}\) to \(5\times10^{-6}\).
\end{abstract}
\maketitle
\raggedbottom
\papercontents
\clearpage

\section{Introduction}

The Schwinger model is quantum electrodynamics in two spacetime dimensions with a single Dirac fermion~\cite{Schwinger,CJS}.
At topological angle $\theta=\pi$, increasing the fermion mass~$m$ drives a phase transition~\cite{Coleman,Hamer,Byrnes}.
Below the critical mass $m_{\rm c}$, the vacuum is unique and invariant under charge conjugation.
The electric field changes sign under this symmetry, so its vacuum expectation value vanishes.
Above $m_{\rm c}$, charge conjugation is spontaneously broken, and the two degenerate vacua carry opposite electric fields.

Near this Ising transition, the correlation length diverges as $|m-m_{\rm c}|^{-1}$~\cite{Byrnes,Arguello,Fujii}.
To observe critical behavior out to a distance~$L$, we must tune $m$ close enough to $m_{\rm c}$ that the correlation length exceeds~$L$.
Dempsey \textit{et al.}~\cite{DempseyCollider} simulated soliton--antisoliton collisions in the broken phase.
A soliton interpolates between the two vacua, and its mass vanishes linearly as $m$ approaches $m_{\rm c}$ from above.

Matrix product state calculations on finite and infinite chains~\cite{Arguello,Fujii} and a calculation in the bosonized theory~\cite{Okuda} give $m_{\rm c}\simeq g/3$, where $g$ is the gauge coupling.
On a chain of eight trapped ions, Kokail \textit{et al.}~\cite{Kokail} observed signs of the transition in the order parameter and entanglement entropy as they varied the bare mass at zero background field.
To tune a simulation to criticality at lattice spacing~$a$, we need to know how far the critical mass lies from its continuum value.
This shift depends on the choice of lattice fermions.

For staggered fermions, shifting the bare mass by $g^2a/8$~\cite{Dempsey} removes the term linear in~$a$~\cite{LudwigUrbach}.
At our precision, even a sixth-degree polynomial in $(ga)^2$ fails to fit the critical masses.
The leading omitted terms are proportional to $(ga)^4\ln^2(ga)$ and $(ga)^4\ln(ga)$.
We determine the coefficient of the double logarithm by matching the lattice theory to its Symanzik effective theory~\cite{Symanzik} at short distances.
Modes with wavelengths of order $a$ enter through the coefficients of local operators.

The coefficient of the single logarithm also depends on the response of the critical mass to a weak coupling between the densities of right- and left-moving fermions.
We vary this coupling on the staggered chain and measure the mass shift needed to keep a ratio of energy gaps fixed.
We evaluate both logarithmic terms using the finite part of this response and our continuum estimate of $m_{\rm c}/g$.
Their combined contribution to the critical mass in units of $g$ is $-1.4\times10^{-6}$ at $ga=0.1$ and $-1.3\times10^{-5}$ at $ga=0.2$.

For Wilson fermions, the same density response enters at first order in~$a$.
A canonical transformation that removes the Wilson term from the free Hamiltonian generates an electric dipole interaction.
For first-order energy shifts, the anomalous axial Ward identity relates this dipole term to the same density interaction and a shift in the gauge coupling.

From the bare Wilson critical mass we subtract the bare mass at which the electric field vanishes at $\theta_{\rm ref}=\pi/2$.
The density response predicts the slope of the subtracted mass at $ga=0$.
Conversely, we extract the slope from Wilson spectra, fixing the continuum critical mass and the coefficient of $(ga)^2\ln(ga)$.
We thus infer the staggered $(ga)^4\ln(ga)$ coefficient more precisely than we can from the staggered critical masses alone.

Using the coefficient relations derived below, we obtain
\begin{equation*}
  \frac{m_{\rm c}}{g}=0.333\,557\,413\,12(16)
\end{equation*}
from a correlated continuum extrapolation of the staggered critical masses at thirteen lattice spacings.
The number in parentheses gives the conditional fit uncertainty.
We test the extrapolation to infinite chain length by comparing its predictions with measurements on longer chains.

Section~\ref{sec:prd-schwinger} describes the spectral condition and the error estimates.
Sections~\ref{sec:prd-schwinger-staggered} and~\ref{sec:prd-schwinger-wilson} present the lattice corrections and numerical tests for staggered and Wilson fermions, respectively.
In Sec.~\ref{sec:inverse}, we infer the staggered logarithmic coefficient from Wilson data.
The appendices give details of the derivations and extrapolations.

\section{Locating the transition}\label{sec:prd-schwinger}
\subsection{Continuum conventions and the finite-chain spectrum}
We take time to be continuous throughout. Our conventions for the gauge field and the topological angle are fixed by the Euclidean action
\begin{equation}
 S_{\rm E}=\int d\tau\,dx\left[
 \bar\psi(\gamma_\mu D_\mu+m)\psi+\frac{F^2}{2g^2}
 +\frac{i\theta}{2\pi}F\right].
 \label{eq:prd-schwinger-action}
\end{equation}
Here $D_\mu=\partial_\mu+iA_\mu$ and $F=\partial_\tau A_x-\partial_x A_\tau$. With this choice of gauge field, the coupling $g$ appears in the Maxwell term. We define $\gamma_5=i\gamma_\tau\gamma_x$. The projectors $(1+\gamma_5)/2$ and $(1-\gamma_5)/2$ select the right- and left-handed components $\psi_R$ and $\psi_L$, respectively. We use Minkowski signature $(+,-)$ and continue the Minkowski time as $t_{\rm M}=-i\tau$, with $\gamma_\tau=\gamma^0$ and $\gamma_x=-i\gamma^1$. The Dirac adjoint in operator notation is then $\bar\psi=\psi^\dagger\gamma_\tau$. In the Euclidean path integral, $\psi$ and $\bar\psi$ are independent Grassmann fields.

The transition at $\theta=\pi$ is in the Ising universality class. A change in $\theta$ couples to the electric field, the Ising order parameter~\cite{Fujii}. Ohata~\cite{Ohata} found that the long-distance electric field correlator near the transition follows the scaling function of the quantum Ising chain. The coefficient of the spin operator is proportional to $\theta-\pi$ to leading order and vanishes by symmetry at $\theta=\pi$. We tune $m/g$ until the coefficient $t$ of the Ising energy operator also vanishes. We denote the continuum critical ratio by $c_0=m_{\rm c}/g$.

We compute the neutral spectrum of an open chain of $N$ sites and length $L=Na$ using the density matrix renormalization group (DMRG)~\cite{White}. If $E_0,E_1,E_2$ are the three lowest neutral-sector energies in increasing order, we tune the fermion mass until
\begin{equation}
 \label{eq:finite-gap} F_L=\frac{E_2-E_0}{E_1-E_0}-\frac32=0 .
\end{equation}
We call the solution $m_*(a,N)$ the pseudocritical mass. In the numerical analysis we refer to it as the three-level root. The ratio $3/2$ follows from the Ising spectrum with identical fixed boundaries (Appendix~\ref{app:prd-schwinger-length}). For both discretizations we use the gap ratio proposed for staggered fermions by Arguello Cruz \textit{et al.}~\cite{Arguello}. At $ga=1/\sqrt{50}$ the infinite-chain extrapolations agree closely, but the origin of the discrepancy between our finite-chain masses and their fitted values remains unresolved (Appendix~\ref{sec:prd-methods-mass}). At each spacing $a$ we extrapolate the pseudocritical masses to $L=\infty$. We then extrapolate the resulting critical masses to $a=0$ (Appendix~\ref{sec:prd-methods-mass} and Sec.~\ref{sec:prd-schwinger-wilson}).

\subsection{Response of the critical mass}\label{sec:prd-response}
Suppose we add a weak interaction between neighboring densities, with strength $\kappa$. At fixed mass it changes $F_L$ in Eq.~\eqref{eq:finite-gap} by $(\partial_\kappa F_L)\delta\kappa$ to first order. To restore the gap ratio we must change $q=m/g$ by $-(\partial_\kappa F_L/\partial_q F_L)\delta\kappa$. Both derivatives can be measured in the unperturbed energy eigenstates at the pseudocritical mass (Appendix~\ref{sec:prd-methods-density}).

In the infinite chain the condition $t=0$ plays the role of $F_L=0$. Let $h_i$ multiply a local operator in the continuum Hamiltonian that describes the lattice theory at long distances. The Symanzik expansion~\cite{Symanzik,BNW,HMS,SteffensUrbach} gives the coefficients $h_i$ as functions of $q$ and $a$. We first vary these coefficients independently to find how each operator affects the critical mass. Let $q_\star(\boldsymbol h)$ solve $t(q_\star,\boldsymbol h)=0$ and write $c_0=q_\star(\boldsymbol 0)$. We assume that the Ising thermal scaling field $t$ is smooth and that $\partial_q t\ne0$ where we cross the critical surface~\cite{Wegner}. Differentiation at $q=c_0$ and zero sources gives
\begin{equation}
 R_i=\left.\frac{\partial q_\star}{\partial h_i}\right|_0
 =-\left.\frac{\partial_{h_i}t}{\partial_q t}\right|_0,\qquad
 q_\star(\boldsymbol h)=c_0+\sum_i R_i h_i+O(|\boldsymbol h|^2).
 \label{eq:prd-linear-response}
\end{equation}
The normalization of $t$ cancels in the ratio.

The response depends on the definition of the operator. In particular, a short-distance subtraction proportional to the mass operator moves a finite contribution between $R_i$ and the matched mass. We therefore use the same cutoff on fermion momenta and the same prescription for contact terms for staggered and Wilson fermions. In the infinite-volume continuum theory rotation invariance projects a single insertion onto its scalar part. Two insertions of nonzero spin can also have a scalar component.

For later use, suppose $h_i=\epsilon v_i(q)+\epsilon^2 w_i(q)+\cdots$, with $\epsilon$ a power of $ga$. Logarithms may occur in the coefficients. The lattice critical mass solves $q_{\rm lat}=q_\star(\boldsymbol h(q_{\rm lat},a))$. Writing $q_{\rm lat}=c_0+d_1\epsilon+d_2\epsilon^2+\cdots$, we obtain
\begin{equation}
 d_1=R_i v_i,\qquad
 d_2=R_i w_i+\tfrac12 R_{ij}v_i v_j+d_1 R_i v_i',
 \qquad R_{ij}=\left.\frac{\partial^2 q_\star}{\partial h_i\partial h_j}\right|_0 .
 \label{eq:prd-spacing-response}
\end{equation}
Repeated indices are summed. We evaluate $v_i,w_i$ and the derivative $v_i'=\partial_q v_i$ at $q=c_0$ and fixed $a$. The last term accounts for the change in the matching coefficients as we retune the fermion mass. A related expansion was used in the bosonized theory~\cite{Okuda}.

\subsection{Extrapolations and numerical errors}\label{sec:prd-fit-average}
At each spacing we vary the range of chain lengths and the powers of $1/L$ in the fit. In the subsequent continuum extrapolation we vary the largest spacing and the terms in the expansion in $a$. Unless stated otherwise, we retain fits with positive residual degrees of freedom and $\chi^2/{\rm dof}\le2$.

Following Jay and Neil~\cite{JayNeil}, we assign a fit $j$ with $k_j$ parameters and $n_j$ omitted points the weight $p_j\propto\exp[-\chi_j^2/2-k_j-n_j]$, with $\sum_jp_j=1$. The factor $e^{-n_j}$ arises from counting one extra parameter per omitted point in the Akaike information criterion~\cite{NeilSitison}. Jay and Neil derive these weights from a likelihood for Monte Carlo data. Our DMRG errors come from convergence tests, and we assume no sampling distribution for them. We therefore use the weights without interpreting them as posterior model probabilities. For estimates $X_j$ with uncertainties $\sigma_j$ we quote
\begin{equation}
 \overline X=\sum_j p_j X_j,\qquad
 \sigma^2=\sum_j p_j\left[\sigma_j^2+(X_j-\overline X)^2\right].
 \label{eq:weight}
\end{equation}
The first term in Eq.~\eqref{eq:weight} propagates the assigned errors and the second measures the weighted spread of the fitted values. Many fits have $\chi^2/{\rm dof}$ well below one. When their $\chi^2$ values differ little, the penalties for parameters and omitted points favor low orders and wide fit ranges. We therefore test equal weights separately in the length and spacing extrapolations. We also track how far individual length models move the continuum result.

\section{Staggered fermions}\label{sec:prd-schwinger-staggered}
\subsection{Mass convention and bulk expansion}

On an open chain of $N$ sites the staggered Hamiltonian~\cite{Banks} is
\begin{equation}
 H_{\rm lat}=m_{\rm lat}\sum_{n=0}^{N-1}(-1)^n s_n
 +\sum_{n=0}^{N-2}\left[\frac{g^2a}{2}\left(L_n+\frac{\theta}{2\pi}\right)^2
 -\frac{i}{2a}\left(\chi_n^\dagger U_n\chi_{n+1}-\mathrm{h.c.}\right)\right].
 \label{eq:staggered-hamiltonian}
\end{equation}
Here $m_{\rm lat}$ is the bare staggered mass. At lattice spacing $a$ we use the shifted mass $m=m_{\rm lat}+g^2a/8$~\cite{Dempsey} and write $M=ma$. The site occupation number is $s_n=\chi_n^\dagger\chi_n$, and $U_n$ raises the integer link flux $L_n$ by one. We fix the exterior fluxes to $L_{-1}=L_{N-1}=0$. Gauss's law gives $L_n-L_{n-1}=s_n-[1-(-1)^n]/2$. The flux offset $\theta/(2\pi)$ corresponds to the $\theta$ term in Eq.~\eqref{eq:prd-schwinger-action}.

We set $z=ga$ and write $u_{\rm c}(z)$ for the value of $m/g$ at the infinite-chain transition. For the extrapolation to $c_0=u_{\rm c}(0)$ we use
\begin{equation}
 u_{\rm c}(z)=c_0+c_2z^2+z^4\left[-\frac{3c_0}{64\pi^2}\ln^2 z
                  +b_{4L}\ln z+b_4\right]+\cdots .
 \label{eq:prd-schwinger-critical-mass-expansion}
\end{equation}
Comparing the staggered and continuum Hamiltonians in the infinite chain fixes $c_2$ and the coefficient of $z^4\ln^2 z$ in terms of $c_0$. To determine $b_{4L}$ we also need the response of the critical mass to a density interaction. We fit $b_4$ when we include the nonlogarithmic fourth-order term.

Ludwig and Urbach~\cite{LudwigUrbach} showed that, with the shifted mass and periodic boundary conditions, all odd powers of $a$ vanish in the Symanzik Hamiltonian. In our conventions the antiunitary transformation of Appendix~\ref{app:prd-staggered-fields} on an even periodic chain takes $(m,\theta)$ to $(-m,\theta-\pi)$ at the same spacing. We assume that after the low momenta have been subtracted, the local coefficients are analytic in $m$ and $g^2$ at fixed matching scale. We also assume that the local coefficients can depend on the background angle and the choice of boundary flux only through the local electric field. With these assumptions the transformation permits only terms of even mass dimension in the bulk Hamiltonian density. A term of dimension $D$ carries $a^{D-2}$ times possible logarithms. For our open chains we use this expansion only after taking the infinite-length limit. The one-site translation moves the ends of the chain, so the argument does not constrain the boundary terms in the same way~\cite{LudwigUrbach}.

\subsection{The quadratic shift}
At order $a^2$ the scalar operators that can shift the bulk critical mass are the mass term, the Maxwell term and the four-fermion operator $Q=j_\mu j_\mu/4$, where $j_\mu=\bar\psi\gamma_\mu\psi$. In Hamiltonian notation $Q=n_R n_L$, where $n_R=\psi_R^\dagger\psi_R$ and $n_L=\psi_L^\dagger\psi_L$. We define the local product with the momentum cutoff and subtractions of Appendix~\ref{app:prd-staggered-response}. We absorb the first two corrections into $m_{\rm eff}$ and $g_{\rm eff}$ and write the third as $x_Q z^2 Q$ in the effective Lagrangian.

We match the free vacuum energy, its first Coulomb correction and the response of the vacuum energy to a background electric flux (Appendix~\ref{app:prd-staggered-leading}). We work at $g\ll m\ll 1/a$, where the Coulomb interaction can be treated perturbatively. Locality of the matching allows us to use the resulting coefficients at $\theta=\pi$ and $m/g\simeq c_0$, where the weak-coupling expansion of the vacuum energy would fail. Through order $a^2$ we find
\begin{equation}
 \frac{m_{\rm eff}}m=1-\frac{(ma)^2}{16},\qquad
 \frac{g_{\rm eff}}g=1+\frac{z^2}{32\pi},\qquad x_Q=0 .
 \label{eq:sch-leading-match}
\end{equation}
Since $x_Q$ vanishes, we need no independent measurement of the response to $Q$ at this order. To this order the scalar part of the effective theory is just the continuum Schwinger model with parameters $m_{\rm eff}$ and $g_{\rm eff}$. It is critical when their ratio is $c_0$. Substituting $ma=z\,u_{\rm c}(z)$ into Eq.~\eqref{eq:sch-leading-match} and expanding $m_{\rm eff}/g_{\rm eff}=c_0$ gives
\begin{equation}
 c_2=\frac{c_0^3}{16}+\frac{c_0}{32\pi}.
 \label{eq:sch-c2}
\end{equation}
The coefficient of $z^2\ln z$ vanishes (Appendix~\ref{app:prd-staggered-leading}).

\subsection{The fourth-order logarithms and the density response}
At fourth order, integrating out high momenta generates both $Q$ and an electric dipole interaction. Inserting these interactions into the mass correction at lower momenta gives the double logarithm in Eq.~\eqref{eq:prd-schwinger-critical-mass-expansion} (Appendix~\ref{app:prd-staggered-logs}). The single logarithm depends on how these interactions change the critical mass. The axial Ward identity and Maxwell's equations reduce the dipole contribution to a density interaction and a shift of $g$. In the combination that multiplies the logarithm, the dipole contributes $2Q$ in addition to the original $Q$. Hence the factor of three in the response term of Eq.~\eqref{eq:sch-single-log}.

We add the following nearest-neighbor density interaction to the staggered Hamiltonian in Eq.~\eqref{eq:staggered-hamiltonian}.
\begin{equation}
 \delta H=\frac{\kappa}{4a}\sum_{n=0}^{N-2}
       (s_n-\tfrac12)(s_{n+1}-\tfrac12).
 \label{eq:sch-staggered-source}
\end{equation}
Here $s_n-\tfrac12$ is the occupation number at site $n$ measured from half filling. Let $u_{\rm c}(z,\kappa)$ be the critical mass ratio of the infinite chain with this interaction. We define the slope at $\kappa=0$ and its finite part by
\begin{equation}
 b_\kappa(z)=\left.\frac{\partial u_{\rm c}(z,\kappa)}
                         {\partial\kappa}\right|_{\kappa=0},
 \qquad b_{\rm fin}=\lim_{z\to0}\left[b_\kappa(z)-\frac{c_0}{2\pi}\ln z\right].
 \label{eq:sch-density-response}
\end{equation}
At low momenta the perturbation in Eq.~\eqref{eq:sch-staggered-source} gives $\kappa Q$ in the Hamiltonian density. At high momenta it shifts the mass and the fermion velocity. The mass shift accounts for the logarithm subtracted in Eq.~\eqref{eq:sch-density-response}. Including the finite parts of both shifts (Appendix~\ref{app:prd-staggered-response}), we find
\begin{equation}
 b_{4L}=-\frac{17c_0}{768\pi^2}-\frac{3c_0^3}{64\pi}
        -\frac{3b_{\rm fin}}{16\pi}.
 \label{eq:sch-single-log}
\end{equation}
On the staggered chain we find \mbox{$b_{\rm fin}=-0.063\,875\,5(30)$} (Appendix~\ref{sec:prd-methods-density}). Equation~\eqref{eq:sch-single-log} then gives \mbox{$b_{4L}=0.002\,510\,46(18)$}. The unsubtracted slope diverges logarithmically as $z\to0$. Comparing it with the critical line of Ref.~\cite{Arguello} requires the same mass subtraction, including the finite part (Appendix~\ref{app:prd-staggered-response}). For Wilson fermions the same $b_{\rm fin}$ enters the critical mass at order $z$ (Sec.~\ref{sec:prd-schwinger-wilson}).

\subsection{Resolving the logarithms in the critical mass}
\begin{figure}[htbp]
\centering
\includegraphics[width=.96\linewidth]{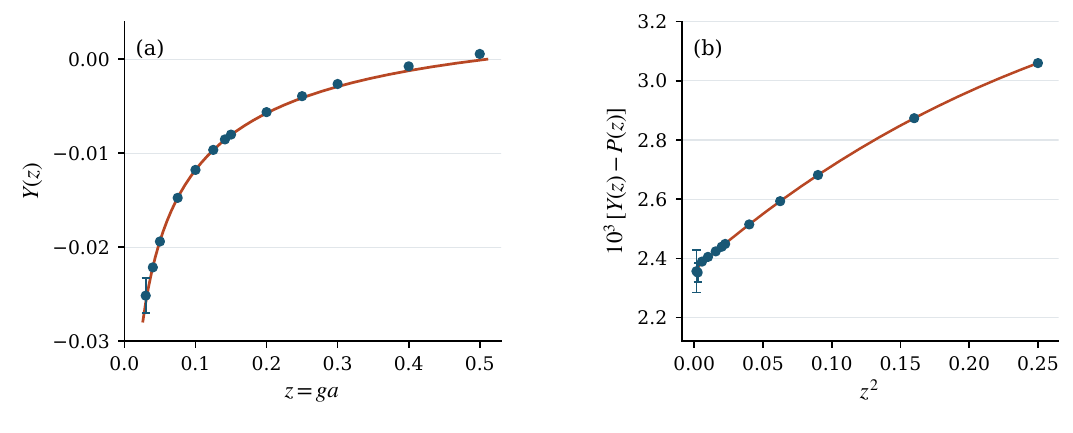}
\caption{Fourth-order terms in the staggered critical mass. (a) The curve shows $P(z)+0.002\,405$, with the constant chosen to match $Y(0.10)$. This tests the shape of $P$. (b) After subtracting $P(z)$ we compare the data with the polynomial in $z^2$ from the full-range fit with $n_b=4$ in Eq.~\eqref{eq:sch-continuum-fit}. We omit $z=0.03$ in (b) because the error in $Y$ there is $0.0019$. The bars propagate the diagonal errors of $u_{\rm c}(z)$ at fixed $c_0$ and $c_2$. The fits use the full covariance.}
\label{fig:logs}
\end{figure}

To isolate the fourth-order correction, we subtract $c_0+c_2z^2$ from $u_{\rm c}(z)$. We compare the scaled remainder $Y$ with the logarithmic terms $P$, where
\begin{equation}
 Y(z)=\frac{u_{\rm c}(z)-c_0-c_2z^2}{z^4},
 \qquad
 P(z)=-\frac{3c_0}{64\pi^2}\ln^2z+b_{4L}\ln z .
 \label{eq:staggered-remainder}
\end{equation}
If $u_{\rm c}(z)$ were a polynomial in $z^2$, $Y(z)$ would approach a constant. Figure~\ref{fig:logs} shows the pronounced curvature at small $z$. Subtracting $P(z)$ leaves a much weaker dependence on the spacing.

For a quantitative comparison we fit the thirteen critical masses at $0.03\le z\le0.50$ to polynomials of degrees one through six in $z^2$, varying the upper limit on $z$. The smallest $\chi^2/{\rm dof}$ among the 24 fits is $85.8$. We then add $z^4P(z)$ to each polynomial, leaving $c_2$ free and keeping the number of fit parameters unchanged. Ten fits now have $\chi^2/{\rm dof}\le2$ (Appendix~\ref{sec:prd-methods-mass}). The fitted $c_2=0.005\,637\,54(12)$ agrees with $0.005\,637\,443\,2$ from Eq.~\eqref{eq:sch-c2}.

\subsection{Continuum critical mass}
We now impose the relation between $c_2$ and $c_0$ in Eq.~\eqref{eq:sch-c2}. We also express both fourth-order logarithmic coefficients in terms of $c_0$ and the measured $b_{\rm fin}$. We fit the thirteen infinite-chain critical masses with their full covariance, varying the largest spacing and the highest power of $z^2$ in Eq.~\eqref{eq:sch-continuum-fit}. Averaging the fitted intercepts gives
\begin{equation}
 c_0=0.333\,557\,413\,12(16).
 \label{eq:sch-bulk-result}
\end{equation}
The fit uncertainty is conditional on the coefficient relations, the numerical errors assigned to the finite-chain roots and our fit procedure. In units of $10^{-10}$ the contributions are $1.15$ from the errors within the joint length fits and the full uncertainty at the four coarser spacings, $0.82$ from the spread among the joint length fits, and $0.75$ from the spread among continuum fits. Their sum in quadrature is $1.60$.

We tested the sensitivity to the length extrapolation by repeating the continuum analysis separately for each of the 90 retained length models. Of these, 87 admit at least one acceptable continuum fit. Their estimates differ from Eq.~\eqref{eq:sch-bulk-result} by $-3.47$ to $+3.44$ in units of $10^{-10}$. The largest absolute shift, $3.5\times10^{-10}$, depends on the candidate models and the assigned errors. It has no assigned coverage probability. The fit uncertainty already includes the weighted spread among length models.

The earlier determinations $0.333\,561(4)$, $0.333\,556(5)$ and $0.333\,555(5)$~\cite{Arguello,Fujii,Okuda} agree with Eq.~\eqref{eq:sch-bulk-result}. Their quoted uncertainties range from $4\times10^{-6}$ to $5\times10^{-6}$ and reflect different sources of error. For example, Arguello Cruz \textit{et al.}~\cite{Arguello} use the spread among four criticality criteria. We use one criterion and vary the extrapolation of its finite-chain roots.

Adding nine longer chains to the original 104 raises $c_0$ by $2.16\times10^{-10}$ (Table~\ref{tab:sch-grid}). Adding just the chains at $(ga,N)=(0.04,5000)$ and $(0.075,3332)$ raises it by $2.12\times10^{-10}$. With all nine additions the number of individual estimates above the weighted result falls from 73 of 87 to 49 of 87. Restricting the highest inverse power of length to six or seven shifts the estimate by $-1.80$ or $+0.83$ in units of $10^{-10}$. Fitting separate amplitudes at each spacing lowers it by $2.76$ in the same units. One sixth-order model carries $97\%$ of the weight in this last subset. For that model only one of the 24 continuum fits passes the selection.

Shifting the root at $(ga,N)=(0.04,5000)$ or $(0.075,3332)$ by $10^{-10}$ changes $c_0$ by about $1.26\times10^{-10}$ or $0.75\times10^{-10}$, respectively (Table~\ref{tab:root-sensitivity}). At $(0.075,3332)$, tightening the truncation threshold from $10^{-14}$ to $10^{-15}$ lowers the root by $2.03\times10^{-12}$ and $c_0$ by $1.60\times10^{-12}$. We have no such check at $(0.04,5000)$. Quadrupling the assigned errors of both roots lowers $c_0$ by $1.64\times10^{-10}$. Individual estimates then reach $9.86\times10^{-10}$ above Eq.~\eqref{eq:sch-bulk-result}.

At $(ga,N)=(0.1,1500)$ the root falls by $1.60\times10^{-10}$ when we tighten the threshold from $10^{-12}$ to $10^{-14}$. This change exceeds the assigned error of $10^{-10}$. We use the 113 roots of Eq.~\eqref{eq:sch-bulk-result} as the common reference for Table~\ref{tab:root-sensitivity}. Substituting all 32 tighter results raises $c_0$ by $2.56\times10^{-11}$. If we also quadruple the errors of the 31 unchecked roots at $0.1\le ga\le0.2$, the net shift is $-0.84\times10^{-10}$. We use the factor of four to test sensitivity to the assumed errors. The checks do not establish an error bound for the remaining roots.

To test the role of the matching relations we keep the same thirteen critical masses and covariance. Fitting $b_{4L}$ increases the fit uncertainty by a factor of $1.31$. Fitting $c_2$ as well gives $c_0=0.333\,557\,412\,86(55)$. If we also allow $z^2\ln z$ and fit the coefficient of $z^4\ln^2 z$ independently, we obtain $0.333\,557\,414\,5(42)$. Thus the mass can be determined with a fit uncertainty of $4.2\times10^{-9}g$ even without the coefficient relations, within the assumed expansion in even powers and logarithms.

Table~\ref{tab:sch-grid} also shows what happens when we add eight spacings used in Ref.~\cite{Arguello}. In the length fits each spacing has its own infinite-chain critical mass, but several spacings can share the coefficients of a polynomial in $z$ that describes a finite-length correction. Adding data can therefore change the estimates at the original spacings and their covariance. Appendix~\ref{sec:prd-methods-mass} isolates the effect of the extra points on the continuum extrapolation.

\begin{table}[htbp]
\centering
\caption{Continuum extrapolations of the staggered critical mass. Parentheses give conditional fit uncertainties. Shifts from the first row are in units of $10^{-10}$. Restrictions on the length fits apply to the nine finest spacings.}
\label{tab:sch-grid}
\begin{tabular}{@{}l@{\hspace{1.5em}}r@{\hspace{1.5em}}r@{}}\toprule
Data or fit choice & $m_{\rm c}/g$ & Shift\\\midrule
Thirteen spacings, 113 chains & $0.333\,557\,413\,12(16)$ & 0\\
Original 104 chains at all thirteen spacings & $0.333\,557\,412\,91(12)$ & $-2.16$\\
All 21 spacings & $0.333\,557\,413\,37(14)$ & $+2.45$\\
Omit $ga=1/\sqrt{50}$ & $0.333\,557\,413\,15(16)$ & $+0.26$\\
$gL\le120$ & $0.333\,557\,412\,55(58)$ & $-5.77$\\
$gL\le100$ & $0.333\,557\,412\,54(45)$ & $-5.83$\\
$gL\le80$ & $0.333\,557\,411(22)$ & $-25.03$\\
Equal weights for length fits & $0.333\,557\,413\,26(21)$ & $+1.39$\\
No shared amplitudes & $0.333\,557\,412\,85(12)$ & $-2.76$\\
Highest inverse power $p_{\max}=6$ & $0.333\,557\,412\,94(12)$ & $-1.80$\\
Highest inverse power $p_{\max}=7$ & $0.333\,557\,413\,21(18)$ & $+0.83$\\
Lower cuts near 40 and 50 only & $0.333\,557\,413\,19(17)$ & $+0.68$\\
Lower cut near 50 only & $0.333\,557\,413\,35(20)$ & $+2.23$\\\bottomrule
\end{tabular}
\end{table}

\begin{table}[htbp]
\centering
\caption{Sensitivity to the three-level roots and their errors. Shifts from Eq.~\eqref{eq:sch-bulk-result} are in units of $10^{-10}$. We repeat both extrapolations and model selection for each row. The last two columns give the count and range of length estimates with an accepted continuum fit. Only the first block uses measured shifts at fixed errors. Pairs denote $(ga,N)$. The fine roots have $ga\le0.2$.}
\label{tab:root-sensitivity}
\small
\begin{tabular}{@{}l@{\hspace{1.5em}}r@{\hspace{1.5em}}r@{\hspace{1.5em}}r@{}}
\toprule
Change from the reference fit & Weighted shift & Count & Range of shifts\\
\midrule
None & $0$ & 87 & $[-3.47,+3.44]$\\
Tighter root at $(0.075,3332)$ & $-0.02$ & 87 & $[-3.47,+3.42]$\\
Tighter root at $(0.1,1500)$ & $+0.30$ & 87 & $[-3.03,+3.83]$\\
Tighter root at $(0.2,752)$ & $+0.05$ & 87 & $[-3.47,+3.43]$\\
All 32 tighter roots & $+0.26$ & 88 & $[-2.61,+3.80]$\\
\midrule
Root at $(0.04,5000)$ lowered by $10^{-10}$ & $-1.24$ & 87 & $[-4.10,+2.41]$\\
Root at $(0.04,5000)$ raised by $10^{-10}$ & $+1.28$ & 88 & $[-2.84,+4.46]$\\
Root at $(0.075,3332)$ lowered by $10^{-10}$ & $-0.75$ & 88 & $[-4.13,+2.40]$\\
Root at $(0.075,3332)$ raised by $10^{-10}$ & $+0.74$ & 87 & $[-3.42,+4.47]$\\
\midrule
Errors $\times4$ at $(0.04,5000)$ and $(0.075,3332)$ & $-1.64$ & 87 & $[-5.05,+9.86]$\\
Errors $\times4$ on all nine additional chains & $-1.87$ & 87 & $[-3.22,+7.00]$\\
Errors $\times4$ at $ga=0.1$, $N=1752,2000$ & $-0.07$ & 88 & $[-2.62,+3.64]$\\
Errors $\times4$ on 31 unchecked roots at $0.1\le ga\le0.2$ & $-0.66$ & 104 & $[-2.28,+2.56]$\\
Same error change and all 32 tighter roots & $-0.84$ & 104 & $[-1.71,+2.66]$\\
\midrule
Errors on all fine roots $\times0.5$ & $-0.14$ & 48 & $[-2.03,+2.36]$\\
Errors on all fine roots $\times2$ & $-0.36$ & 110 & $[-4.48,+4.36]$\\
Within-spacing correlation $0.5$ on fine roots & $-0.72$ & 76 & $[-3.12,+2.85]$\\
Within-spacing correlation $0.9$ on fine roots & $+2.15$ & 17 & $[-1.47,+2.41]$\\
Negative drift on fine roots & $-1.25$ & 87 & $[-4.46,+2.20]$\\
Positive drift on fine roots & $+1.25$ & 87 & $[-2.47,+4.67]$\\
\bottomrule
\end{tabular}
\end{table}
\FloatBarrier

\section{Wilson fermions}\label{sec:prd-schwinger-wilson}
\subsection{The Wilson term and the density interaction}
We now change the fermion action and keep the same spectral condition. With a two-component fermion $\phi_n$ on each site the Hamiltonian of Ref.~\cite{Angelides} is
\begin{equation}
 H_{\rm W}=\frac1a\sum_n\left[(am_{\rm lat}+r)\bar\phi_n\phi_n
 +\left(\bar\phi_n\frac{r+i\gamma^1}{2}\phi_{n+1}+{\rm h.c.}\right)\right]
 +\frac{g^2a}{2}\sum_n L_n^2 ,
 \label{eq:wilson-hamiltonian}
\end{equation}
with $\bar\phi_n=\phi_n^\dagger\gamma^0$, $\gamma^0=\sigma_x$, $\gamma^1=i\sigma_z$, and Wilson parameter $r>0$. We number the sites from $0$ to $N-1$. The mass term runs over all sites, and the hopping and electric terms run over the $N-1$ internal links. Here $L_n$ includes the background flux written separately in Eq.~\eqref{eq:staggered-hamiltonian}, so $L_{-1}=\theta/(2\pi)$ at the left boundary. Gauss's law then gives the flux on the link between sites $n$ and $n+1$ as $L_n=L_{n-1}+\phi_n^\dagger\phi_n-1$. We take $\theta=\pi$. We match the light modes to the continuum theory of Eq.~\eqref{eq:prd-schwinger-action}. For these modes, the free part of Eq.~\eqref{eq:wilson-hamiltonian} is the Dirac Hamiltonian with mass $m_{\rm lat}$ plus the Wilson term $(ra/2)\bar\psi(-\partial_x^2)\psi$. Let $u_{\rm c}^{\rm W}(z)\equiv m_{\rm lat,c}(a)/g$ be the infinite-chain bare critical mass in units of $g$.

Why should the density response measured with staggered fermions enter the Wilson critical mass? At first order in $a$ a canonical transformation removes the Wilson term from the free Hamiltonian (Appendix~\ref{app:prd-wilson}). It changes the velocity to $v=1+ram/2$ and generates an electric dipole $(rag^2/4)\int L_{\rm el}T$, where $L_{\rm el}$ is the continuum electric flux and $T$ the Hermitian pseudoscalar density. Urbach~\cite{UrbachWilson} obtained both the velocity correction and the electric dipole term by a related transformation in three spatial dimensions.

For first-order energy shifts the anomalous axial Ward identity gives $2m\int L_{\rm el}T=4\int Q+(g^2/\pi)\int L_{\rm el}^2$. Thus the dipole induces $Q=n_Rn_L$ with coefficient $rag^2/(2m)$ and changes the coefficient of the electric energy. Both effects are of order $z$ near criticality.

We use Eq.~\eqref{eq:sch-density-match} in Appendix~\ref{app:prd-staggered-response} to express the response to $Q$ in terms of $b_{\rm fin}$. The dependence of the dipole contribution on the matching scale $\Lambda$ cancels that of the mass shift $(g^2ra/4\pi)\ln[4/(r\Lambda a)]$ from momenta above $\Lambda$. Including the logarithmic correction of order $z^2$, we obtain the bare critical mass ratio (Appendix~\ref{app:prd-wilson})
\begin{equation}
 u_{\rm c}^{\rm W}(z)=c_0+z\left[\frac{r}{4\pi}\ln z+w_1\right]
 +z^2\left[w_{2L}\ln z+w_2\right]+O(z^3\ln^kz).
 \label{eq:wilson-critical-mass}
\end{equation}
The coefficients of $z$ and $z^2\ln z$ are
\begin{equation}
 w_1=r\left[\frac{c_0^2}{4}+\frac{b_{\rm fin}}{2c_0}-\frac{1}{4\pi}\ln\frac{2}{r}\right],\qquad
 w_{2L}=\frac{c_0(4-3r^2)}{32\pi}.
 \label{eq:wilson-coefficients}
\end{equation}
The three terms in $w_1$ arise from the velocity shift, the finite density response, and the short-distance lattice integral together with the finite mass and velocity corrections in Eq.~\eqref{eq:sch-density-match}. At $r=1$ these contributions are $0.027\,815$, $-0.095\,749$, and $-0.055\,159$. Using the staggered measurement of $b_{\rm fin}$ we thus predict $w_1=-0.123\,093(5)$ before fitting the bare critical masses for Wilson fermions. The additive shift of the bare mass gives the coefficient $r/(4\pi)$ of $z\ln z$. At second order, the mass, velocity, and electric-energy terms give $w_{2L}=0.003\,318\,0$ at $r=1$. Appendix~\ref{app:prd-wilson} gives the assumptions in this matching and expresses $w_2$ in terms of a second-order continuum response.

Kenna, Pinto, and Sexton~\cite{Kenna} studied the weak-coupling motion of partition-function zeros for Euclidean Wilson fermions. Shimizu and Kuramashi~\cite{ShimizuKuramashi} used Lee--Yang and Fisher zeros to show that the endpoint of the first-order transition at $\theta=\pi$ is in the Ising universality class. In our continuous-time formulation the leading logarithm describes an additive shift of the critical mass on the spatial lattice.

Angelides \textit{et al.}~\cite{Angelides} determined the additive mass shift $m_{\rm add}$ by requiring the electric field to vanish in the middle of the chain. In Appendix~\ref{app:prd-wilson} we derive its leading term,
\begin{equation}
 \frac{m_{\rm add}}{g}=\frac{r}{4\pi}\,z\ln\frac{8\sqrt\pi}{rz}+\cdots.
 \label{eq:wilson-mass-shift}
\end{equation}
The leading term is independent of the reference angle $\theta_{\rm ref}$ at which the electric field is set to zero, provided $\sin\theta_{\rm ref}\ne0$. We choose $\theta_{\rm ref}=\pi/2$ to define $m_{\rm add}$ and determine the bare critical mass at $\theta=\pi$. At this reference angle the mass shift has no terms at order $z^2$ in the infinite chain (Appendix~\ref{app:prd-wilson}). Adding Eqs.~\eqref{eq:wilson-critical-mass} and \eqref{eq:wilson-mass-shift} therefore gives
\begin{equation}
 \frac{m_{\rm r,c}}{g}
 =c_0+Krz+z^2\bigl[w_{2L}\ln z+w_2(r)\bigr]+O(z^3\ln^k z).
 \label{eq:wilson-renormalized}
\end{equation}

Here $m_{\rm r,c}=m_{\rm lat,c}+{m_{\rm add}}$. The two $z\ln z$ terms have canceled. Combining the finite terms gives our prediction for the slope per unit $r$,
\begin{equation}
 K=\frac{c_0^2}{4}+\frac{b_{\rm fin}}{2c_0}+
   \frac{\ln(4\sqrt{\pi})}{4\pi}=0.087\,931(5).
 \label{eq:subtracted-slope}
\end{equation}
We used only staggered data for $c_0$ and $b_{\rm fin}$ in this prediction. In the notation of Appendix~\ref{app:prd-wilson}, $\mathcal D=-2\pi b_{\rm fin}/c_0-\ln(4\sqrt{\pi})$ and $K=c_0^2/4-\mathcal D/(4\pi)$.

\subsection{Test at unit Wilson parameter}
We tune the bare mass on each open chain to the same gap ratio $3/2$ as for staggered fermions. At $r=1$ we have twelve spacings from $ga=1$ to $0.08$ (Table~\ref{tab:wilson-roots}). The longest chains reach $gL=100$ except at the three finest spacings, where they reach 60. We estimate the resulting bias by repeating the analysis of the longer chains with the same restriction on $gL$.

\begin{figure}[htbp]
\centering
\includegraphics[width=.69\linewidth]{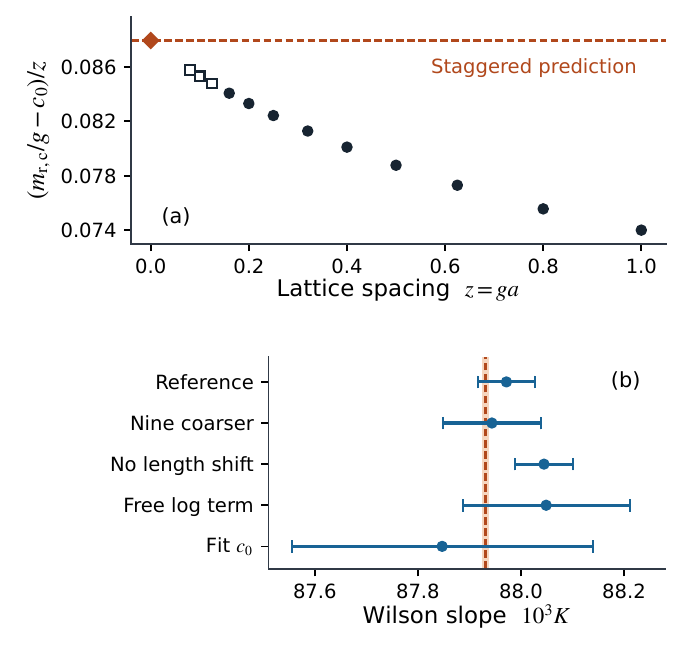}
\caption{Critical mass for Wilson fermions at $r=1$. (a) We plot $(m_{\rm r,c}/g-c_0)/z$ with $c_0$ from the staggered calculation. The intercept gives the slope $K$. The open squares include a correction for the missing longer chains. Errors are smaller than the symbols. The diamond is the staggered prediction. (b) Fitted intercepts compared with the staggered prediction (vertical band). We vary one choice at a time, dropping the three squares, retaining them without their length correction, fitting the coefficient of $z^2\ln z$ in $m_{\rm r,c}/g$, or fitting the continuum critical mass ratio $c_0$. In the last fit $c_0$ also sets the coefficient of $z^2\ln z$.}
\label{fig:wilson}
\end{figure}

We test Eq.~\eqref{eq:subtracted-slope} by extrapolating $(m_{\rm r,c}/g-c_0)/z$ to $z=0$ [Fig.~\ref{fig:wilson}(a)]. At $z=0.10$, for example, the linear term alone predicts an excess of $0.008\,793$, while we measure $0.008\,531$. Including the quadratic terms with $w_2(1)\simeq-0.0195$ gives $0.00852$. The latter estimate uses the fit to all three values of $r$ below, which includes this point. For our main test we take $c_0$ from Eq.~\eqref{eq:sch-bulk-result} and set the coefficient of $z^2\ln z$ in $m_{\rm r,c}/g$ to $c_0/(32\pi)$. We fit the slope without using the measured density response as a constraint and obtain
\begin{equation}
 K_{\rm Wilson}=0.087\,972(55).
 \label{eq:K-test}
\end{equation}
The difference from the staggered prediction $0.087\,931(5)$ is $0.000\,041$, or $0.7$ times the two quoted uncertainties combined in quadrature. The relative fit uncertainty of $0.063\%$ assumes the staggered intercept, the predicted $z^2\ln z$ coefficient and the corrections for the three series that end at $gL=60$. Omitting these series gives $0.087\,944(94)$, while retaining them without correction gives $0.088\,045(57)$. The corresponding differences are $0.1$ and $2.0$ times the combined uncertainties. These comparisons share inputs, so we use the ratios only as measures of agreement.

Fitting the continuum mass from the Wilson spectra gives $K=0.08785(29)$ when we retain the relation $w_{2L}=c_0/(32\pi)$. Fitting $c_0$ and $w_{2L}$ independently gives $K=0.0880(14)$, a relative uncertainty of $1.6\%$. Appendix~\ref{app:subtracted} gives the fits underlying Fig.~\ref{fig:wilson}(b).

We can also work with the bare critical masses. With the coefficients of $z\ln z$ and $z^2\ln z$ fixed by Eqs.~\eqref{eq:wilson-critical-mass} and~\eqref{eq:wilson-coefficients} we find $w_1=-0.123\,040(46)$, compared with $-0.123\,093(5)$ from Eq.~\eqref{eq:wilson-coefficients}. This comparison uses the same spectra as Eq.~\eqref{eq:K-test}.

For $w_1$ the relative difference is $4.3\times10^{-4}$. Varying the correction for the shorter chains by $\pm30\%$ shifts $w_1$ by about $2\times10^{-5}$. Omitting the correction increases the absolute difference from the prediction to $1.18\times10^{-4}$ (Appendix~\ref{app:wilson-numerics}). A separate estimate using only neighboring spacings gives differences between $+7.5\times10^{-5}$ and $+8.8\times10^{-5}$ for the four finest pairs (Appendix~\ref{app:wilson-numerics}).

The bare critical masses constrain the coefficient of $z\ln z$ more tightly than that of $z^2\ln z$. Fitting the coefficient of $z\ln z$ gives $0.0793(5)$, compared with $r/(4\pi)=0.0796$. The fitted $w_{2L}=0.0023(15)$ gives a much weaker test of the second-order logarithm. In fits at $r=1$ alone, fixing the coefficients of both logarithms gives $w_2=-0.0214(18)$. Table~\ref{tab:prd-coefficient-tests} lists the inputs and tests at each order.

\subsection{Changing the Wilson parameter}
We repeated the test at $r=0.5$ and $r=2$ with eleven and thirteen spacings reaching $ga=0.1$ and $ga=0.0625$, respectively (Appendix~\ref{app:wilson-numerics}). With the two logarithmic coefficients fixed to their predicted values, the fitted $w_1$ differs from the prediction by $+3.4\times10^{-5}$ at $r=0.5$ and $-5.8\times10^{-5}$ at $r=2$ after averaging over fit forms and ranges. A single fit to all thirteen points at $r=2$ with third-order logarithms and free $w_1$ gives a difference of $(-4.3\pm2.1)\times10^{-5}$.

Allowing the leading logarithmic coefficient to vary and dividing it by $r$ gives $0.0781(20)$ and $0.0791(12)$, respectively, compared with $1/(4\pi)$. To test the coefficient of $z^2\ln z$ we first fix $w_1$ to its predicted value. In units of $c_0/(32\pi)$ the fitted $w_{2L}$ is $3.1(5)$ and $-7.5(13)$, respectively, compared with $4-3r^2=3.25$ and $-8$. The fitted $w_{2L}$ at $r=2$ depends appreciably on whether $w_1$ is fixed. Allowing $w_1$ to vary moves $w_{2L}$ to $-11.8(15)$ in the same units.

The matching calculation gives the $r$ dependence of $w_2(r)$ up to one continuum response $\mathcal B$ [Eq.~\eqref{eq:wilson-finite-quadratic}]. With $w_1$ and the coefficients of $z\ln z$ and $z^2\ln z$ fixed, a joint fit at $r=0.5,1,2$ gives $\mathcal B\simeq-0.007$ and $w_2(1)\simeq-0.0195$. The estimate depends on the terms used for the higher orders. Appendix~\ref{app:prd-wilson} defines the continuum response, and Appendix~\ref{app:wilson-numerics} compares the fits.

\section{Inferring the staggered logarithm from Wilson critical masses}\label{sec:inverse}
How well can we determine $b_{4L}$ from the Wilson critical masses if we know $c_0$ but have no separate measurement of $b_{\rm fin}$? Eliminating $b_{\rm fin}$ between Eqs.~\eqref{eq:sch-single-log} and \eqref{eq:subtracted-slope} gives
\begin{equation}
 b_{4L}=-\frac{17c_0}{768\pi^2}+\frac{3c_0^3}{64\pi}
 -\frac{3c_0}{8\pi}\left[K-\frac{\ln(4\sqrt\pi)}{4\pi}\right].
 \label{eq:inversion}
\end{equation}
Inserting $K_{\rm Wilson}$ from Eq.~\eqref{eq:K-test} and holding $c_0$ at the staggered estimate gives $b_{4L}=0.002\,508\,8(22)$. For comparison, fitting $c_0$ and $b_{4L}$ to the staggered critical masses, with $c_2$ and the double-logarithm coefficient determined by $c_0$, gives $b_{4L}=0.002\,483(39)$. Both values agree with $0.002\,510\,46(18)$ from the density perturbation. The first fit uses the staggered estimate of $c_0$, which itself incorporates the density measurement. The second fit uses the same staggered spectra but imposes no constraint from that measurement.

At $r=1$ a change in $b_{\rm fin}$ enters $m_{\rm r,c}/g$ multiplied by $z/(2c_0)$, but enters $u_{\rm c}(z)$ multiplied by $-3z^4\ln z/(16\pi)$. The Wilson fit is sensitive to $c_0$ because an error $\delta c_0$ shifts the ordinate in Fig.~\ref{fig:wilson}(a) by $-\delta c_0/z$. When we determine $c_0$ from the Wilson data and set $w_{2L}=c_0/(32\pi)$, we obtain $b_{4L}=0.002\,514(12)$. The correlation of $c_0$ and $K$, including the spread among fits, is $-0.966$. We propagate their covariance through Eq.~\eqref{eq:inversion} in each fit before averaging. Fitting $w_{2L}$ independently of $c_0$ gives $0.002\,507(54)$. Table~\ref{tab:precision} also shows the effect of changing the fit weights.

We can bypass the subtraction by using the bare Wilson critical masses. Solving the first of Eqs.~\eqref{eq:wilson-coefficients} at $r=0.5,1,2$ gives $b_{\rm fin}=-0.06383(9)$, $-0.06384(3)$, and $-0.063\,895(24)$, respectively. The direct measurement on the staggered chain gives $-0.063\,875\,5(30)$ (Appendix~\ref{sec:prd-methods-density}).

\section{Conclusions}
A density interaction that first affects the staggered critical mass at fourth order in $a$ contributes to the Wilson critical mass at first order. For staggered fermions its coefficient vanishes at order $a^2$, leaving only shifts of the mass and gauge coupling at that order. For Wilson fermions the axial Ward identity relates the electric dipole interaction to the same density product. We can therefore measure the response on the staggered chain and predict the slope in Fig.~\ref{fig:wilson}. Conversely, the Wilson data constrain the staggered logarithmic coefficient most tightly when the continuum critical mass is already known.

With the staggered coefficient relations imposed, the correlated extrapolation gives $m_{\rm c}/g=0.333\,557\,413\,12(16)$. The quoted fit uncertainty depends on the numerical errors and the fit procedure. At fixed input errors the largest absolute shift among the 87 individual length extrapolations is $3.5\times10^{-10}$. The last digits remain sensitive to the choice of length models and to the roots at $(ga,N)=(0.04,5000)$ and $(0.075,3332)$. Tightening the truncation threshold at $(0.075,3332)$ shifts $c_0$ by $-1.60\times10^{-12}$. The corresponding check at $(0.04,5000)$ remains open. Releasing all four coefficient constraints gives $0.333\,557\,414\,5(42)$ within the even-power expansion with logarithms.

Chains at $gL=300$ to 400 would test predictions beyond the present maximum of 250. For Wilson fermions, extending the three series that end at $gL=60$ would remove the need to estimate the missing length dependence from coarser lattices.

\section*{Data and code}
The data and analysis code for staggered and Wilson fermions are in the Zenodo archive~\cite{AnalysisArchive}. The file \texttt{input/series.json} contains the finite-chain roots. Running \texttt{reproduce.py} regenerates the continuum fits, the sensitivity tests in Table~\ref{tab:root-sensitivity} and the four predictions in Appendix~\ref{sec:prd-methods-mass}. The file \texttt{results/mass\_inputs.json} gives the infinite-chain masses and their covariance.

\section*{Acknowledgments}
We thank Kohei Fujikura for developing and sharing the gauge-invariant VUMPS code used in Ref.~\cite{Fujii}.
We used a modified version of his code for the infinite-chain ground-state calculations in Appendix~\ref{sec:prd-methods-mass}.
Computations used the Heian cluster at the Yukawa Institute for Theoretical Physics and an Apple M2 Ultra Mac Studio. This work was supported in part by JST PRESTO Grant Number JPMJPR23F3. Codex (OpenAI) and Claude (Anthropic) assisted with derivations, simulations, data analysis and writing.

\appendix

\section{Finite-length corrections to the gap ratios}\label{app:prd-schwinger-length}

We use two spectral conditions to estimate the same infinite-chain critical mass. The first uses only the three lowest levels. The second uses seven levels to cancel the leading finite-length correction. We derive the cancellation and relate the first surviving correction in the seven-level estimate to a logarithm in the three-level estimate.

At the critical mass and $\theta=\pi$ the low-energy spectrum of the neutral open Schwinger chain is that of the Ising conformal field theory on a strip with identical fixed boundary conditions. Its partition function is the character of the Virasoro vacuum representation, with central charge $c=\tfrac12$ and highest weight $h=0$~\cite{CardyBoundary,Arguello}. The level-one descendant $L_{-1}\lvert0\rangle$ vanishes, so the first seven conformal weights are $0,2,3,4,4,5,5$.

We estimate the infinite-chain critical mass $g u_{\rm c}(z)$ at each spacing $z=ga$ from finite chains of length $L=Na$. Write $u=gL$ and $\Delta_j=(E_j-E_0)/g$, where $E_0,\ldots,E_6$ are the seven lowest energies in ascending order. Define
\begin{equation}
 \boldsymbol r=(r_3,r_4,r_5)
 =\frac{1}{\Delta_1}\left(\Delta_2,\frac{\Delta_3+\Delta_4}{2},
                                      \frac{\Delta_5+\Delta_6}{2}\right).
\end{equation}
At criticality the gaps are asymptotically proportional to the Ising weights. The two states at $h=4$ and the two at $h=5$ enter through their mean gaps, so $\boldsymbol r$ tends to $(3/2,2,5/2)$. At finite $L$ the condition $r_3=3/2$ defines the three-level pseudocritical mass $m_*$. To construct a more rapidly convergent estimate, we need the changes of all three ratios under the leading bulk perturbations.

\textit{Cancellation of the leading correction.} For a periodic chain, Arguello Cruz \textit{et al.} combined gap ratios to cancel the leading finite-size correction [Eq.~(46) of Ref.~\cite{Arguello}]. We construct the corresponding combination for identical fixed boundaries. Two dimension-four bulk operators change the ratios at order $u^{-2}$~\cite{LiuBoundaries}. We normalize the unperturbed gap at weight $h$ to $h$ and denote the first-order shift of its mean by $\eta d_h$. Expanding $r_h=(h+\eta d_h)/(2+\eta d_2)$ shows that the shift in the ratio is $\eta(d_h-hd_2/2)/2$. A contribution linear in $h$ therefore cancels.

For $T\bar T$ we have $d_h=(h-1/48)^2-(1/48)^2$ up to an overall factor. The subtraction removes the ground-state shift. For $h=3,4,5$ the changes of the ratios are proportional to $(3,8,15)/2$.

For the spin-four operator we can omit the part linear in $h$ and take $d_h$ to be the mean of $r^3+s^3$ over pairs of distinct positive half-integer Majorana modes $r<s$ with $r+s=h$. For example, the two pairs at $h=4$ are $(1/2,7/2)$ and $(3/2,5/2)$, giving $d_4=(43+19)/2=31$. With $d_2=7/2$ the ratio shift is proportional to $(d_4-2d_2)/2=12$. Repeating this calculation for all three weights gives $(21/4,12,30)$.

The two correction vectors are therefore proportional to $\boldsymbol v_1=(3,8,15)$ and $\boldsymbol v_2=(7,16,40)$. The weighted sum $\boldsymbol w\cdot\boldsymbol r$ cancels both corrections for any amplitudes, since $\boldsymbol w=\boldsymbol v_1\times\boldsymbol v_2=(80,-15,-8)$ is orthogonal to both correction vectors. We define $m_7$ as the finite-chain pseudocritical mass for which
\begin{equation}
 \boldsymbol w\cdot\boldsymbol r=80r_3-15r_4-8r_5=80(3/2)-15(2)-8(5/2)=70 .
\end{equation}
Multiplication by $\Delta_1$ gives the seven-level condition in Appendix~\ref{sec:prd-methods-mass}. Close to criticality the ratios vary linearly with $u(m/g-u_{\rm c})$. A correction of order $u^{-2}$ in the ratios would thus generate a shift of order $u^{-3}$ in the pseudocritical mass. The projection removes this shift.

\textit{Logarithm from the boundary.} The next correction relates the two pseudocritical masses. A spin-four bulk operator of dimension five contains a dimension-four boundary operator in its expansion near either end of the strip. At distance $y$ from the end the coefficient behaves as $y^{4-5}=1/y$. Integrating from a microscopic distance to a fixed fraction of $L$ produces $\ln L$ plus a constant. We calculate both pieces to relate $B_4(z)$, the coefficient of $u^{-4}\ln(u/50)$ in $m_*/g$, to $A_{\rm seven}(z)$, the coefficient of $u^{-4}$ in $m_7/g$.

The strip matrix elements can be obtained by reflecting the Majorana field at the boundary. Use coordinates $\zeta,\bar\zeta=\pm i\vartheta$ at equal time with $\vartheta=\pi y/L$. In a state with occupied positive half-integer modes $\mathcal N$, the chiral contraction at separation $\xi$ is
\begin{equation}
 G_{\mathcal N}(\xi)=[2\sinh(\xi/2)]^{-1}+2\sum_{r\in\mathcal N}\sinh(r\xi).
\end{equation}
Within a local product subtract $1/\xi$ before taking coincident points. With $\Phi=-\tfrac12:\partial^2\psi\,\partial\psi\,\psi:$ in the chiral coordinate, the dimension-five operator on the strip is $i[\Phi(\zeta)\psi(\bar\zeta)+\psi(\zeta)\Phi(\bar\zeta)]/2$. Wick-contract this expression and integrate over $\epsilon<\vartheta<\pi-\epsilon$. Drop the boundary power divergences and retain the coefficient of $\ln(2/\epsilon)$ and the finite part.

The states at $h=2,3,4,5$ have two occupied modes whose sum is $h$. For each integrated matrix element subtract the ground-state value and average over the pairs at fixed $h$. If the resulting gap matrix element is $m_h$, its contribution to $r_h$ is $(m_h-h m_2/2)/2$. This gives the logarithmic and finite responses $D_h,K_h$ in Eq.~\eqref{eq:strip-ratios}. Applying the same gap-ratio subtraction to the gap matrix element of the thermal operator, $-2\sum_{r\in\mathcal N}1/(\pi r)$, gives $T_h$.
\begin{equation}
\begin{array}{c|rrr}
h & 3 & 4 & 5\\ \hline
\pi T_h & 8/5 & 128/35 & 320/63\\
D_h & 21/4 & 12 & 30\\
K_h & -24953/1200 & -17113/525 & -32153/378
\end{array}.
\label{eq:strip-ratios}
\end{equation}
To see which parts survive the projection, let $\delta u_m=m/g-u_{\rm c}(z)$. The change of $r_h$ due to mass detuning is proportional to $T_h u\,\delta u_m$. The dimension-five perturbation contributes a term proportional to $u^{-3}[D_h\ln(2/\epsilon)+K_h]$. Each perturbation has a single normalization common to all three ratios.

For a fixed microscopic cutoff at each end, $\epsilon$ scales as $1/L$. Replacing $\ln(2/\epsilon)$ by $\ln(u/50)$ shifts $\boldsymbol K$ by a multiple of $\boldsymbol D$. Since $\boldsymbol D=(3/4)\boldsymbol v_2$ is orthogonal to $\boldsymbol w$, both the logarithm and this convention-dependent shift drop out of the seven-level condition. Solving the three- and seven-level conditions for $\delta u_m$ and taking the ratio eliminates the two unknown normalizations,
\begin{equation}
 \frac{B_4(z)}{A_{\rm seven}(z)}=
 \frac{D_3/T_3}{(\boldsymbol w\cdot\boldsymbol K)/(\boldsymbol w\cdot\boldsymbol T)}
 =\frac{105/32}{-29183/1920}=-\frac{900}{4169}.\label{eq:prd-sch-gap-log-ratio}
\end{equation}

\section{Matching the staggered Hamiltonian}\label{app:prd-schwinger}

\subsection{Continuum densities and electric energy for staggered fermions}\label{app:prd-staggered-fields}

We derive the two ingredients of the staggered bulk expansion used in Sec.~\ref{sec:prd-schwinger-staggered}, the smooth and alternating parts of the density and the mass shift from the background charge. In the hopping term of Eq.~\eqref{eq:staggered-hamiltonian}, a free plane wave $e^{ikna}$ has energy $\sin(ak)/a$. The slopes at the Fermi points $k=0$ and $k=\pi/a$ are $+1$ and $-1$, respectively.

For $|p|a\ll1$, the slowly varying waves $e^{ipna}$ near $k=0$ give $\psi_R$. Near $k=\pi/a$, the site phase becomes $(-1)^n e^{ipna}$, giving the staggered factor in the left-moving component,
\begin{equation}
 \chi_n\simeq\sqrt a\,[\psi_R(na)+(-1)^n\psi_L(na)],
 \qquad
 \psi=\begin{pmatrix}\psi_R\\\psi_L\end{pmatrix}.
 \label{eq:prd-staggered-field-decomposition}
\end{equation}
The factor $\sqrt a$ converts the continuum field normalization to the lattice one. At leading order the free Hamiltonian in this basis is $p\sigma_3+m_{\rm lat}\sigma_1$, where $p$ is measured from each Fermi point and $\sigma_i$ are the Pauli matrices. The factor $(-1)^n$ in the mass term interchanges the two momentum regions. The Dirac Hamiltonian has the form $p\gamma^0\gamma^1+m_{\rm lat}\gamma^0$. Comparing the mass and kinetic terms gives $\gamma^0=\sigma_1$ and $\gamma^0\gamma^1=\sigma_3$, so $\gamma^1=\sigma_1\sigma_3=-i\sigma_2$. In the Euclidean convention of Eq.~\eqref{eq:prd-schwinger-action}, these give $\gamma_\tau=\sigma_1$, $\gamma_x=-\sigma_2$ and $\gamma_5=\sigma_3$.

We define the reference vacuum by setting $m_{\rm lat}=g=0$ and $U_n=1$ in Eq.~\eqref{eq:staggered-hamiltonian} and filling the negative-energy modes, $-\pi/a<k<0$. These modes occupy half the Brillouin zone, so the mean occupation number per site in the bulk is $\langle s_n\rangle_{\rm hf}=(a/2\pi)\int_{-\pi/a}^{0}dk=\tfrac12$. For a bilinear $X$, write $\mathopen{:}X\mathclose{:}_{\rm hf}=X-\langle X\rangle_{\rm hf}$. Keeping the modes near the two Fermi points in the lattice number operator gives, to leading order,
\begin{equation}
\begin{aligned}
 s_n-\tfrac12 &= \mathopen{:}s_n\mathclose{:}_{\rm hf}\\
 &\simeq a\mathopen{:}\left[\psi_R^\dagger\psi_R+\psi_L^\dagger\psi_L
 +(-1)^n(\psi_R^\dagger\psi_L+\psi_L^\dagger\psi_R)\right]\mathclose{:}_{\rm hf}\\
 &=a\left[\rho+(-1)^n S\right].
\end{aligned}
\label{eq:prd-staggered-occupation-decomposition}
\end{equation}
Here $\rho=\mathopen{:}\psi^\dagger\psi\mathclose{:}_{\rm hf}$ is the smooth density. The one-body density matrix of the reference vacuum is diagonal in momentum. The cross terms connect the two Fermi regions and have zero vacuum expectation. Using $\gamma_\tau=\sigma_1$, the alternating density is
\begin{equation}
 S=\mathopen{:}(\psi_R^\dagger\psi_L+\psi_L^\dagger\psi_R)\mathclose{:}_{\rm hf}
 =\psi_R^\dagger\psi_L+\psi_L^\dagger\psi_R
 =\psi^\dagger\sigma_1\psi=\bar\psi\psi .
 \label{eq:prd-staggered-alternating-density}
\end{equation}

To calculate the electric energy we must add the staggered background charge to the occupation number relative to half filling. Write $q_n=s_n-[1-(-1)^n]/2$ and $\widetilde X(k)=\sum_n e^{-ikna}X_n$ for $X=q,L$. In momentum space Gauss's law reads $\widetilde q(k)=(1-e^{-ika})\widetilde L(k)$. Solving for the nonzero modes of the flux gives their electric energy~\cite{Berruto},
\begin{align}
 H_{{\rm E},\,k\ne0}
 &=\frac{g^2a^2}{2}\int_{k\ne0}\frac{dk}{2\pi}\,
      \widetilde L(-k)\widetilde L(k)
   =\frac{g^2}{2}\int_{k\ne0}\frac{dk}{2\pi}\,
      \widetilde q(-k)V_a(k)\widetilde q(k),
 \label{eq:prd-staggered-electric-energy}\\
 V_a(k)&=\frac{a^2}{|1-e^{-ika}|^2}=\frac{a^2}{4\sin^2(ak/2)} .
 \label{eq:prd-staggered-electric-coefficient}
\end{align}
Here $V_a(k)$ is the Fourier transform of the lattice Coulomb potential. Each integral in Eq.~\eqref{eq:prd-staggered-electric-energy} is the infinite-volume limit of $(Na)^{-1}$ times a sum over the nonzero momenta on a periodic lattice of $N$ sites.

For even $N$, the staggered background $(-1)^n/2$ in $q_n=(s_n-\tfrac12)+(-1)^n/2$ has Fourier amplitude $N/2$ at $k=\pi/a$ only. Its cross term with $s_n-\tfrac12$ and its square give
\begin{equation}
\begin{aligned}
 \Delta H_{\rm E}
 &=\frac{g^2}{2Na}V_a(\pi/a)
    \left[N\sum_n(-1)^n(s_n-\tfrac12)+\frac{N^2}{4}\right]\\
 &=\frac{g^2a}{8}\sum_n(-1)^n s_n+\frac{Ng^2a}{32}.
\end{aligned}
\label{eq:prd-staggered-background-energy}
\end{equation}
The first term replaces $m_{\rm lat}$ by $m_{\rm lat}+g^2a/8$ in Eq.~\eqref{eq:staggered-hamiltonian}. The second shifts all energies by the same constant.

\begingroup
\textit{Even powers in the bulk expansion.}
Consider the periodic chain with even $N$. Let $|0\rangle$ be the empty fermion state and $|\mathrm{full}\rangle=\chi_0^\dagger\cdots\chi_{N-1}^\dagger|0\rangle$. The integer link flux eigenvalues $\lambda_n$ label the state $|\boldsymbol\lambda\rangle$. For occupied sites $n_1<\cdots<n_p$, set
\begin{align}
 \mathcal A\bigl(\chi_{n_1}^\dagger\cdots\chi_{n_p}^\dagger|0\rangle
                    \otimes|\boldsymbol\lambda\rangle\bigr)
 &=\chi_{-n_1}\cdots\chi_{-n_p}|\mathrm{full}\rangle
                    \otimes|\boldsymbol\lambda^{\mathcal A}\rangle,\\
 \lambda_n^{\mathcal A}&=\lambda_{-n-1}+\frac{1+(-1)^n}{2}.
\end{align}
Site and link indices are taken modulo $N$. This map permutes the orthonormal basis states up to fermionic signs and preserves Gauss's law. Its antilinear extension defines the antiunitary operator $\mathcal A$. It gives $\mathcal A\chi_n\mathcal A^{-1}=\chi_{-n}^\dagger$ and $\mathcal A U_n\mathcal A^{-1}=U_{-n-1}$. In the hopping term the sign from exchanging two fermion operators cancels the sign from conjugating $i$.

Write $\alpha=\theta/(2\pi)$ and define the real-time electric field strength on link $n$ by $F_n(\alpha)=g^2[L_n-(-1)^n/4+\alpha]$. In terms of the shifted mass $m$ and $F_n(\alpha)$, the periodic Hamiltonian $H(a,m,\alpha)$ has electric energy $a\sum_n F_n(\alpha)^2/(2g^2)$ up to a state-independent constant. The electric field and Hamiltonian transform as
\begin{align}
 \mathcal A F_n(\alpha)\mathcal A^{-1}&=F_{-n-1}(\alpha-\tfrac12),\\
 \mathcal A H(a,m,\alpha)\mathcal A^{-1}&=H(a,-m,\alpha-\tfrac12).
\end{align}
The spacing $a$ is unchanged. The angle $\theta$ enters the shifted Hamiltonian through the allowed values of $F_n$.

In the continuum, $\mathcal A$ replaces each fermion component by its adjoint at $(-t,-x)$. We use fully antisymmetrized products of fermion fields and subtract contact terms in a prescription that preserves this transformation. Consider a Hermitian term with $2k$ fermion fields, $d$ derivatives and $s$ powers of $m$. Comparing the transformed product with the adjoint of the original product reverses the field order and gives $(-1)^k$. The derivatives and mass factors give $(-1)^{d+s}$. The electric field strength and $g^2$ are even under the transformation and have dimension two. The sign of a term of total mass dimension $D$, including the powers of the couplings, is therefore $(-1)^{k+d+s}=(-1)^D$.

In the local short-distance expansion of Sec.~\ref{sec:prd-schwinger-staggered}, the allowed fluxes change with $\theta$, but only the local field strength appears in the coefficients. Invariance under the transformation requires even $D$. After subtracting the low-momentum contributions, a homogeneous term of dimension $D$ has a factor $a^{D-2}$, possibly multiplied by powers of $\ln(a\Lambda)$, where $\Lambda$ is a fixed physical matching scale. Products of insertions preserve even powers. The selection rule applies to the assumed bulk expansion after taking the infinite-chain limit.
\par
\endgroup
\begingroup
\subsection{Leading correction to the staggered critical mass}\label{app:prd-staggered-leading}

Dempsey \textit{et al.} obtain the mass shift in Eq.~\eqref{eq:prd-staggered-background-energy}, $m=m_{\rm lat}+g^2a/8$, by redefining the link flux in Appendix~B of Ref.~\cite{Dempsey}. At $m=0$ on the periodic lattice, their one-site translation with the flux shift required by Gauss's law maps the Hamiltonian at $\theta$ to that at $\theta+\pi$. We use the same bulk mass convention on the open chains.

\textit{Sources of the leading bulk correction.} Once the background charge has been absorbed into the shifted mass, both hopping and the electric energy produce corrections of order $a^2$. Near the two Fermi points, $k=0$ and $\pi/a$, the free hopping dispersion has cubic terms $\mp a^2p^3/6$, with $p$ measured from the respective Fermi point. These terms give a fermion bilinear with three spatial derivatives.

The site occupation number relative to half filling is $s_n-\tfrac12\simeq a[\rho+(-1)^nS]$ (Eq.~\eqref{eq:prd-staggered-occupation-decomposition}), where $\rho$ is the smooth charge density and $S=\bar\psi\psi$ is the scalar density. The factor $(-1)^n$ shifts a Fourier mode of $S$ from $k$ to $\pi/a+k$. At fixed continuum momentum $k$, expanding $V_a(k)$ and $V_a(\pi/a+k)$ in Eq.~\eqref{eq:prd-staggered-electric-energy} gives the tree-level electric energy quadratic in the two densities,
\begin{equation}
\begin{aligned}
 &\frac{g^2}{2}\int_{k\ne0}\frac{dk}{2\pi}
    \left[\frac{1}{k^2}+\frac{a^2}{12}+\cdots\right]
    \widetilde\rho(-k)\widetilde\rho(k)\\
 &\quad+\frac{g^2}{2}\int\frac{dk}{2\pi}
    \left[\frac{a^2}{4}+\cdots\right]
    \widetilde S(-k)\widetilde S(k).
\end{aligned}
\end{equation}
Here $\widetilde X(k)=\int dx\,e^{-ikx}X(x)$ for $X=\rho,S$, with $|ka|\ll1$ in both integrals. The terms proportional to $a^2$ give $a^2g^2\rho^2/24$ and $a^2g^2S^2/8$ in the Hamiltonian density.

\textit{Scalar operators at order $a^2$.} Short-distance fluctuations can generate other local terms $a^2X$ in the Euclidean effective Lagrangian. We use the matching assumptions of Sec.~\ref{sec:prd-schwinger-staggered} and keep the Maxwell normalization $F^2/(2g^2)$ explicit. With $[\psi]=1/2$, $[D_\mu]=[m]=[g]=1$, and $[F]=2$, the operator $X$ must have mass dimension four.

Gauge invariance, parity, and bulk charge conjugation restrict the possible operators. At both $\theta=0$~\cite{Berruto,BuyensGauge} and $\theta=\pi$~\cite{DempseyTwoFlavor}, bulk charge conjugation combines particle--hole exchange with a one-site translation. The translation leaves an integrated uniform bulk term unchanged. A further restriction follows from the free limit. The fermion Hamiltonian at $g=0$ is quadratic for every $m$, so any term with four or more fermion fields must carry at least one factor of $g^2$. At dimension four this leaves four fields and no derivatives. For one flavor the scalar combinations reduce to $g^2Q$, where $Q=j_\mu j_\mu/4$ and $j_\mu=\bar\psi\gamma_\mu\psi$. In particular, the free limit excludes $m^2Q$. The quadratic form of the free electric energy likewise excludes $(F/g)^4$ at this order.

Although $X$ may contain operators of nonzero spin, only its scalar part can shift the bulk critical mass to first order (Sec.~\ref{sec:prd-response}). To reduce the scalar operators we use integration by parts and the equations of motion, keeping track of local contact terms. For example, $[D_\tau,D_x]=iF$ implies $(\gamma_\mu D_\mu)^2=D^2+\gamma_5F$. The Dirac equation then reduces $m\bar\psi D^2\psi$ to $m^3S-mFP$, where $P=\bar\psi\gamma_5\psi$. The other scalar derivative bilinears likewise reduce to mass terms, the dipole $mFP$, and derivatives of $F$ coupled to currents.

Maxwell's equations, $\partial_\tau F=ig^2j_x$ and $\partial_x F=-ig^2j_\tau$, reduce $(\partial_\mu F)^2/g^2$ to $-g^2j_\mu j_\mu$. To eliminate the dipole we also need the anomalous axial Ward identity~\cite{Manton}. With $j^5_\mu=\bar\psi\gamma_\mu\gamma_5\psi$ we have $j^5_\tau=ij_x$ and $j^5_x=-ij_\tau$, so
\begin{equation}
 \partial^2F=g^2\partial_\mu j^5_\mu=2g^2mP+g^2F/\pi,\qquad \partial^2=\partial_\tau^2+\partial_x^2 .
\end{equation}
Multiplying by $F$ and integrating by parts replaces $mFP$ in the action by $2g^2Q-F^2/(2\pi)$, up to local contact terms. Defining the products in the common matching prescription of Sec.~\ref{sec:prd-response}, we are left with the following scalar terms that can shift the bulk critical mass,
\begin{equation}
 \delta S_{\rm E}^{(2)}=a^2\!\int d\tau\,dx\,\left[
  (\beta m^2+\alpha_m g^2)m\bar\psi\psi
  -2(x_3g^2+\beta_g m^2)\frac{F^2}{2g^2}+x_Qg^2 Q\right].
 \label{eq:sch-bulk-scalar}
\end{equation}
We have dropped a vacuum term that cancels in energy gaps. The first two terms in Eq.~\eqref{eq:sch-bulk-scalar} renormalize $m$ and $g$. Each fractional shift can contain both $M^2=(ma)^2$ and $z^2=(ga)^2$. In particular, combining the gauge term with the Maxwell term of Eq.~\eqref{eq:prd-schwinger-action} gives $g_{\rm eff}^2/g^2=1+2x_3z^2+2\beta_g M^2$ to this order.

The sign of this shift is easiest to check at fixed electric flux. In real time the momentum conjugate to $A_x$ is $\Pi=\mathcal E_{\rm M}/g_{\rm eff}^2-\theta/(2\pi)$, where $\mathcal E_{\rm M}=\partial_{t_{\rm M}} A_x-\partial_x A_0$. The Legendre transform gives the energy density $g_{\rm eff}^2[\Pi+\theta/(2\pi)]^2/2$ at fixed $\Pi$ and $\theta$, as in the flux representation of Eq.~\eqref{eq:staggered-hamiltonian}.

The third term describes an interaction. In Hamiltonian notation $Q=n_Rn_L$ is the product of the right- and left-moving densities $n_R=\psi_R^\dagger\psi_R$ and $n_L=\psi_L^\dagger\psi_L$.
We define this renormalized product by matching the nearest-neighbor lattice density interaction to the continuum theory, treating the induced mass and velocity shifts separately [see Eq.~\eqref{eq:sch-density-match}].

\textit{Matching to bulk energies.} We can determine all five coefficients $\beta,\alpha_m,x_3,\beta_g,x_Q$ in Eq.~\eqref{eq:sch-bulk-scalar} far from the critical point, in the regime $g\ll m\ll1/a$. In this hierarchy we can treat the Coulomb interaction perturbatively. We match the free vacuum energy, its first Coulomb correction, and its dependence on a background flux. The matching uses terms nonanalytic in $m$ or dependent on $\theta$ to distinguish the operator contributions from the local analytic terms that can be subtracted from the vacuum energy. We then use the local matching coefficients at the critical mass.

For a source $h\mathcal O$ in the Euclidean Lagrangian we differentiate $-\ln Z(h)/(LT)$, where $T$ is the Euclidean time extent, and take $T\to\infty$. This gives the vacuum expectation value of $\mathcal O$ together with any local term from differentiating the regulated measure. For the Maxwell term, integrating out the canonical momentum gives a normalization factor independent of the fields and of $\theta$. This normalization factor shifts the vacuum energy density by an additive constant, which we subtract.

\textit{Free fermions.} The vacuum energy per site in lattice units is
$-\int_{-\pi/2}^{\pi/2}\sqrt{M^2+\sin^2 k}\,dk/(2\pi)$.
The coefficient of $M^4\ln(1/M)$ is $1/(16\pi)$. The continuum vacuum energy in the same normalization contains the term $-M^2\ln(1/M)/(2\pi)$. Replacing $m$ by $m(1+\beta M^2)$ in this term gives a coefficient of $-\beta/\pi$ for $M^4\ln(1/M)$. Matching the two coefficients gives $\beta=-1/16$.

\textit{First Coulomb correction.} We use the shifted flux $L'_n=L_n-(-1)^n/4$~\cite{OkudaInterval}. We denote the average over an even and an odd link in the bulk by $\overline{X_n}=(X_0+X_1)/2$. In the free-fermion vacuum we define
\begin{equation}
 V(M)=\overline{\langle(L'_n)^2\rangle}
     =\overline{\operatorname{Var}(L'_n)}+\overline{\langle L'_n\rangle^2}.
 \label{eq:sch-flux-average}
\end{equation}
At $\theta=0$, the first-order Coulomb correction to the energy per site in this convention is $g^2aV(M)/2$, or $g^2V(M)/2$ per unit length.

On a finite open chain Gauss's law gives $L'_n=L'_{-1}+\sum_{i=0}^n(s_i-\tfrac12)$. Since the left boundary flux is fixed, the variance of $L'_n$ is the variance of the number of fermions on sites $0,\ldots,n$. For the free ground state, Wick's theorem gives
\begin{equation}
 \langle s_i s_j\rangle-\langle s_i\rangle\langle s_j\rangle
 =\delta_{ij}P_{ii}-|P_{ij}|^2,\qquad
 P_{ij}=\langle\chi_j^\dagger\chi_i\rangle .
 \label{eq:sch-site-covariance}
\end{equation}
Let $\phi_\alpha(i)$ be the amplitude at site $i$ of the normalized eigenstate $\alpha$ of the free one-particle Hamiltonian. Filling the negative-energy states gives $P_{ij}=\sum_{\alpha\ {\rm occupied}}\phi_\alpha(i)\phi_\alpha^*(j)$. Orthonormality gives $P^2=P=P^\dagger$, and hence $P_{ii}=\sum_j|P_{ij}|^2$. Summing Eq.~\eqref{eq:sch-site-covariance} over the sites to the left of the link gives
\begin{equation}
 \operatorname{Var}(L'_n)
 =\sum_{i\le n}P_{ii}-\sum_{i,j\le n}|P_{ij}|^2
 =\sum_{i\le n<j}|P_{ij}|^2 .
 \label{eq:sch-flux-variance}
\end{equation}

We now relabel the sites relative to an even site in the bulk and take both ends to infinity at fixed $n$. For $j=i+r$ the condition $i\le n<j$ is equivalent to $n-r+1\le i\le n$. Exactly $r$ pairs at separation $r$ therefore contribute to the variance on link $n$. For a single link and for the average over even and odd links, respectively, we obtain
\begin{align}
 \operatorname{Var}(L'_n)
 &=\sum_{r=1}^\infty\sum_{i=n-r+1}^{n}|P_{i,i+r}|^2 ,
 \label{eq:sch-flux-pairs}\\
 \overline{\operatorname{Var}(L'_n)}
 &=\sum_{r=1}^\infty r\,\frac{|P_{0,r}|^2+|P_{1,1+r}|^2}{2}.
 \label{eq:sch-flux-parity}
\end{align}
Indeed, for each offset $n-i=0,\ldots,r-1$, the two links give one even and one odd starting site $i$. Translation by two sites leaves $P_{i,i+r}$ unchanged.

We evaluate the link-flux variance by obtaining $P_{ij}$ from the Fourier transform of $P(k)$. In the basis of momenta $k$ and $k+\pi$ in lattice units, the projector onto the negative-energy band and the Fourier integrals we need are
\begin{equation}
 P(k)=\frac12\left[1-\frac{\sin k\,\sigma_3+M\sigma_1}{\sqrt{M^2+\sin^2 k}}\right],\qquad
 b_j=\int_{-\pi}^{\pi}\frac{dk}{2\pi}\,\frac{\cos(2jk)}{\sqrt{M^2+\sin^2 k}} .
\end{equation}
For odd and even separations the absolute values are $|P_{i,i+2j+1}|=|b_j-b_{j+1}|/4$ for $j\ge0$ and $|P_{i,i+2j}|=M|b_j|/2$ for $j\ge1$. Equation~\eqref{eq:sch-flux-parity} therefore gives
\begin{equation}
 \overline{\operatorname{Var}(L'_n)}
 =\frac1{16}\sum_{j\ge0}(2j+1)(b_j-b_{j+1})^2
  +\frac{M^2}{2}\sum_{j\ge1}j b_j^2
 =\frac{b_0(b_0-b_1)}{16}.
 \label{eq:sch-flux-sum}
\end{equation}
To obtain the last equality we integrate by parts in the definition of $b_j$. This gives
\begin{equation}
 (2j+1)b_{j+1}+(2j-1)b_{j-1}=4j(1+2M^2)b_j
 \qquad (j\ge1).
\end{equation}
Multiplying by $b_j$ and summing over $j\ge1$ cancels all terms in the expanded sums in Eq.~\eqref{eq:sch-flux-sum} except $(b_0^2-b_0b_1)/16$.

The diagonal element $P_{nn}$ gives $\langle s_n-\tfrac12\rangle=-(-1)^n M b_0/2$. Gauss's law then gives $\langle L'_n\rangle=-(-1)^n M b_0/4$ in the bulk vacuum with zero uniform flux. The second term in Eq.~\eqref{eq:sch-flux-average} is therefore $M^2 b_0^2/16$.

Let $K,E$ be the complete elliptic integrals of parameter $p=(1+M^2)^{-1}$, $\delta=1-p$ and $\ell=\ln(4/M)$. Substituting $b_0=2\sqrt p\,K/\pi$ and $b_0-b_1=4E/(\pi\sqrt p)-2M^2 b_0$ into Eq.~\eqref{eq:sch-flux-average}, we obtain
\begin{equation}
 V(M)=\frac{KE-\delta K^2}{2\pi^2}+\frac{\delta K^2}{4\pi^2}
 =\frac{\ell}{2\pi^2}+\frac{M^2}{8\pi^2}+O(M^4\ell^2).
 \label{eq:coulomb-energy}
\end{equation}
The two terms in Eq.~\eqref{eq:coulomb-energy} have opposite $M^2\ell^2$ coefficients, $-1/(4\pi^2)$ from the link-flux variance and $+1/(4\pi^2)$ from the squared mean flux. Their cancellation is what fixes the four-fermion coefficient. A nonzero $x_Q$ would reintroduce a double logarithm through the term $-m^2\ln^2(1/M)/(4\pi^2)$ in $\langle Q\rangle_0$. Hence $x_Q=0$. The coefficient of $M^2\ln M$ in $V(M)$ also vanishes. Once we establish $\beta_g=0$ below, its absence implies $\alpha_m=0$.

\textit{Background field.} At order $g^2$, the $\theta^2$ energy is exactly $g^2a(\theta/2\pi)^2/2$ per site for any $M$, so $\beta_g=0$. The term linear in the background flux couples to the fermion dipole. Its second-order energy shift is the negative sum of squared dipole matrix elements divided by particle--hole excitation energies. At momentum $k$ the interband dipole matrix element has magnitude $|M\cos k|/[2(M^2+\sin^2 k)]$ and the excitation energy in lattice units is $2\sqrt{M^2+\sin^2 k}$. Thus the factor multiplying the background energy becomes $1-2z^2\Pi_0(M)$, where
\begin{equation}
 \Pi_0(M)=\int_{-\pi/2}^{\pi/2}\frac{dk}{2\pi}
 \frac{M^2\cos^2 k}{8(M^2+\sin^2 k)^{5/2}}
 =\frac{1}{12\pi M^2}-\frac{1}{48\pi}+O(M^2\ln M).
 \label{eq:prd-sch-background}
\end{equation}
The finite part of the continuum expression is $-\beta/(6\pi)-x_3$. Equating it to $-1/(48\pi)$ fixes the last coefficient. The three energy calculations together give
\begin{equation}
 (\beta,\alpha_m,x_3,\beta_g,x_Q)=(-1/16,0,1/(32\pi),0,0).
\end{equation}
Since $x_Q=0$, the only scalar effects at this order are the fractional shifts $\delta_m=m_{\rm eff}/m-1=-M^2/16$ and $\delta_g=g_{\rm eff}/g-1=z^2/(32\pi)$. To remain critical we require $(m/g)(1+\delta_m)/(1+\delta_g)=c_0$. Thus the responses to $\delta_m$ and $\delta_g$ in Eq.~\eqref{eq:prd-linear-response} are $-c_0$ and $+c_0$, respectively. Evaluating the shifts at $M=c_0z$ gives the leading correction to $u_{\rm c}(z)$,
\begin{equation}
 c_2z^2=c_0(\delta_g-\delta_m)=\left(\frac{c_0^3}{16}+\frac{c_0}{32\pi}\right)z^2 .
\end{equation}

\textit{Absence of a quadratic logarithm.} Before turning to fourth order we check why $c_2$ contains no logarithm of the spacing. We match fermion correlators at a scale $g,|m|\ll\Lambda\ll1/a$, with a common infrared regulator, and subtract lower-order insertions. Writing $E_k=(k^2+m^2)^{1/2}$, we find the following combination in the order-$a^2$ mass integrand,
\begin{equation}
 a^2\left(-\frac1{6E_k}+\frac{k^2}{6E_k^3}\right)
 =-\frac{a^2m^2}{6E_k^3}.
 \label{eq:fermion-mass-integrand}
\end{equation}
Including the Hartree term from the alternating charge cancels the two $1/|k|$ contributions. The fermion and gauge kinetic terms have no ultraviolet logarithm at this order. The linear response~\eqref{eq:prd-linear-response} at fixed matching scale then gives no $z^2\ln z$ term in the critical mass.

\subsection{Fourth-order logarithms in the staggered critical mass}\label{app:prd-staggered-logs}

\textit{The double logarithm.} We separate momenta at a scale $g,|m|\ll\Lambda\ll1/a$ and hold $\Lambda/g$ fixed as $a\to0$. Two ordered momentum integrations can each produce a logarithm $\ell=\ln(1/a\Lambda)$. We first calculate the interactions induced by the higher momenta and then insert them into the mass correction at lower momenta. In the electrostatic convention we use $\mathcal E=\partial_x A_0$ and $P_{\rm el}=\Psi^\dagger\sigma_2\Psi$ in the two-component chiral basis. Write $f_a(k)=\sin(ak)/a$ and $U_a(k)=V_a(k+\pi/a)$. Antisymmetrizing the two Coulomb vertices for forward scattering of a right and a left mover gives the logarithmic part of the coefficient of $Q$,
\begin{equation}
 \lambda_J\big|_{\log}=g^4\left[\int_{\rm hard}\frac{dk}{2\pi}
 \frac{[V_a(k)-a^2/4][U_a(k)-a^2/4]}{2|f_a(k)|}\right]_{\log}
 =\frac{g^4a^4}{16\pi}\ell .
\end{equation}
The integral covers the full zone outside neighborhoods of the two Fermi points. Near $k=0$, $U_a-a^2/4=a^4k^2/16+\cdots$ and $V_a=1/k^2+\cdots$. Each of the four sides of the two neighborhoods contributes equally to the logarithm.

The second induced interaction is the electric dipole $mP_{\rm el}\mathcal E$. With $W=V_a-U_a$, the response of the occupied-band projector to an electric field has kernel $W f_a'/f_a^3$ near the positive side of the Fermi point. The coefficient of $a^4/k$ is $-1/8$. Multiplying by $-g^2/(4\pi)$ gives $C=g^2a^4\ell/(32\pi)$. The expansion in external momentum $p$ also gives $2Cm(\sigma_1p^2-m\sigma_3 p)$. Removing these derivative terms by the commutator of $iCm\sigma_2 p$ with $\sigma_3p+m\sigma_1+A_0$ adds another $CmP_{\rm el}\mathcal E$, so the full dipole coefficient is $d_E=2C$.

Inserting both induced interactions in the second momentum shell gives
\begin{equation}
 \frac{d\ln m}{d\ell}\bigg|_{\rm nested}
 =\frac{\lambda_J}{2\pi}+\frac{g^2d_E}{\pi}
 =\frac{3z^4}{32\pi^2}\ell,\qquad
 \frac{\delta m}{m}\bigg|_{\ell^2}=\frac{3z^4}{64\pi^2}\ell^2 .
 \label{eq:sm-nested}
\end{equation}
Integrating the term linear in $\ell$ gives the factor of $1/2$ in the double logarithm. One insertion of the $a^4$ correction and two insertions of the $a^2$ correction contribute $5/(192\pi^2)$ and $1/(48\pi^2)$, respectively, to the coefficient of $z^4\ell^2$. Equivalently, the Hartree--Fock insertion and the sunset diagram in the two-Coulomb self-energy give $(1/8+1/16)/(4\pi^2)$. Neither the kinetic term nor the electric energy acquires a double logarithm at this order.

At fixed $\Lambda/g$ we have $\ell=-\ln z-\ln(\Lambda/g)$. Since increasing the effective mass requires a compensating decrease of the critical value of the lattice fermion mass, the coefficient of $z^4\ln^2z$ in $u_{\rm c}(z)$ is $-3c_0/(64\pi^2)$. This argument assumes that the critical surface is smooth and transverse to the mass direction.

\textit{Critical mass through fourth order.} At fixed $\Lambda/g$ the logarithms in Eq.~\eqref{eq:prd-schwinger-critical-mass-expansion} require only linear response, whereas $b_4$ also involves quadratic response. We apply Eq.~\eqref{eq:prd-spacing-response} with $q=u_m\equiv m/g$, $q_\star(\boldsymbol 0)=c_0$, and $\epsilon=z^2$. At fixed $\Lambda/g$ we include the fractional mass and gauge shifts among the sources and write $h_i=z^2v_i(u_m)+z^4w_i(u_m,\ln z)+\cdots$. The leading shift is $d_1=c_2$. At fourth order we obtain
\begin{equation}
 -\frac{3c_0}{64\pi^2}\ln^2 z+b_{4L}\ln z+b_4
 =R_i w_i+\tfrac12 R_{ij}v_i v_j+c_2 R_i v_i',
 \label{eq:sch-quartic-response}
\end{equation}
where $v_i,w_i$ and the derivatives $v_i'$ with respect to $u_m$ are evaluated at $c_0$. Only $w_i$ contains explicit logarithms at fixed $\Lambda/g$. The constant $b_4$, however, receives contributions from all three terms on the right. In addition to the response to fourth-order operators, it includes the quadratic response to second-order operators and the effect of evaluating their coefficients at the critical mass ratio $c_0+c_2z^2$. The quadratic response requires contact subtractions in the same prescription used to match $w_i$. We leave $b_4$ free in the continuum extrapolation.

\textit{The single logarithm.} We calculate $b_{4L}$ in two parts. Integrating out momenta above $\Lambda$ shifts the effective mass ratio and generates a local interaction. Below $\Lambda$ the critical value of the ratio itself changes in response to this interaction. Both effects depend on $\Lambda$. We keep this dependence explicit to check that it cancels in $b_{4L}$.

\textit{Contribution from momenta above $\Lambda$.} We require each internal fermion momentum to lie farther than $\Lambda$ from both Fermi points and subtract the power terms in $\Lambda$. Writing the inverse propagator as $\omega-p\sigma_3-m\sigma_1-\Sigma$, we need the mass term in $\Sigma$ and the corrections to both kinetic terms. At second order in the Coulomb interaction two diagrams contribute. In the first, the one-Coulomb self-energy changes the occupied-band projector in the exchange and direct terms. With $x=a\Lambda$, the result for $\Sigma_m/m$ in units of $z^4/(4\pi^2)$ is
\begin{equation}
 I_{\rm HF}(x)=\tfrac18\left[\ln^2\!\cot(x/2)-(\csc x\cot x)^2\right].
\end{equation}
The second diagram is the sunset. We join two antisymmetrized vertices $\Gamma_{ia;bc}=g^2[V_a(i-b)-V_a(i-c)]\delta_{i+a,b+c}$ by three free propagators. Summing over momentum labels with the volume normalization gives the imaginary-time self-energy
\begin{equation}
 \Sigma_{ij}(\tau)=-\tfrac12\sum_{abcdef}\Gamma_{ia;bc}\Gamma_{de;jf}
 G_{bd}(\tau)G_{ce}(\tau)G_{fa}(-\tau).
 \label{eq:prd-sch-two-coulomb}
\end{equation}
One mass derivative replaces an off-diagonal propagator by $-e^{-|f_a(k)\tau|}/(2|f_a(k)|)$ at $m=0$. After the time integral at zero external frequency, fold the internal momenta onto the triangle $r+s+t=\pi$, $r,s,t\ge x$. Write $V(s)=1/[4\sin^2(s/2)]$, $U(s)=1/[4\cos^2(s/2)]$, $D=\sin r+\sin s+\sin t$, and $A=U(s)-U(t)$. In the same units the integrands for $\Sigma_m/m$ and $\partial_\omega\Sigma$ are
\begin{align}
 D\,{\cal M}={}&\frac{[V(s)-V(t)]A}{\sin r}
 -\frac{A[U(s)-V(t)]}{\sin s}
 -\frac{[U(r)-V(s)][U(r)-U(s)]}{\sin r},\\
 {\cal W}={}&-A^2/D^2 .
\end{align}
For $\partial_p\Sigma_3$, the particle integral at external momentum $p$ in lattice units is
\begin{equation}
 -\frac12\int_{\substack{s,t\ge x\\s+t\le\pi-x-p}}\!
 ds\,dt\,\frac{[U(s+p)-U(t+p)]^2}{\sin s+\sin t+\sin(s+t+p)} .
\end{equation}
The hole contributes the same expression with the momenta reflected. Differentiating the upper limit as well as the integrand adds the edge integral $\int_x^{\pi-2x}ds\, A^2/D$ at $r=x$, $t=\pi-x-s$.

To extract the logarithms we differentiate each triangle integral $I(x)$ with respect to $\ell=\ln(1/x)$. The derivative $-x\,dI/dx$ reduces to three edge integrals rational in $\tan(s/2)$ and $\tan(x/2)$. We subtract the $x^{-4}$ and $x^{-2}$ terms reproduced by the continuum theory and by its order-$a^2$ corrections, respectively. For the mass term this leaves $-x\,dI_m/dx=\ell/8+\ln2/8-3/32+o(1)$. Integrating in $\ell$ and adding the subtracted $I_{\rm HF}=\ell^2/8+(\ln2)\ell/4+O(1)$ gives $3\ln2/8-3/32$ for the coefficient of $\ell$.

For the frequency derivative the corresponding coefficient is $5/192$. For the momentum derivative the interior contributes $17/64$ and the moving edge contributes $-1/8$, giving $9/64$. Normalizing the kinetic terms adds half the frequency correction and subtracts half the momentum correction from the mass correction. The resulting coefficient of the single logarithm in the fractional shift of the mass ratio is
\begin{equation}
 \mathsf B=\frac{1}{4\pi^2}\left[\frac{3\ln2}{8}-\frac{3}{32}
             +\frac12\left(\frac{5}{192}-\frac{9}{64}\right)\right]
 =\frac{72\ln2-29}{768\pi^2}.
 \label{eq:sch-hard-single}
\end{equation}
The mass and electric kinetic terms proportional to $m^2$ give further relative shifts $-2m^2g^2a^4\ell/(64\pi)$ and $-m^2g^2a^4\ell/(64\pi)$. Thus the contribution of the parameter shifts to the coefficient of $z^4\ell$ in the effective ratio, at $m/g=c_0$, is $\mathsf B c_0-3c_0^3/(64\pi)$.

\subsection{Density response and the coefficient of the single logarithm}\label{app:prd-staggered-response}

\textit{Response below $\Lambda$.} In units with $g=1$, the interactions with coefficients $\lambda_J$ and $d_E$ combine into $(z^4\ell/16\pi)\mathcal O_\star$, where $\mathcal O_\star=Q+u_m P_{\rm el}\mathcal E$ and $u_m=m/g$. Let $R_X(\Lambda)$ denote the derivative of the critical ratio with respect to the coefficient of $X$ in the low-momentum Hamiltonian, evaluated at zero source. In particular, write $R_\star=R_{\mathcal O_\star}$.

To stay critical, the lattice critical mass must follow the change in the low-energy critical ratio and compensate the shift of the effective parameters. The double logarithm also contributes to the coefficient of $\ln z$ when we substitute $\ell=-\ln z-\ln(\Lambda/g)$. Combining these terms gives
\begin{equation}
 b_{4L}=\mathsf B c_0-\frac{3c_0^3}{64\pi}
     -\frac{R_\star(\Lambda)}{16\pi}
     -\frac{3c_0}{32\pi^2}\ln(\Lambda/g).
 \label{eq:sch-single-at-scale}
\end{equation}

We next express $R_\star$ in terms of the response to $Q$ alone. In the static convention $\mathcal E=\partial_x A_0=-\mathcal E_{\rm ph}$, where $\mathcal E_{\rm ph}$ is the physical electric field. The axial and Maxwell equations reduce the integrated dipole $u_mP_{\rm el}\mathcal E$ in the Hamiltonian to $2Q+\mathcal E_{\rm ph}^2/(2\pi)$ up to redundant and vacuum terms.

This reduction could in principle generate a contact term proportional to $m\bar\psi\psi$. To check it, we compare the dipole and $2Q$ in the massive free-fermion vacuum with the same momentum cutoff on each fermion. The pseudoscalar trace supplies a factor $p-k$ that cancels the inverse derivative in Gauss's law. Both operators give the exchange term $-m^2 I^2/2$, with $I=\int_{-\Lambda}^{\Lambda}dp/(2\pi E_p)$ in $g=1$ units. A finite mismatch proportional to $m\bar\psi\psi$ would leave an $m^2\ln(\Lambda/|m|)$ term that an analytic vacuum subtraction could not remove.

The original $Q$ in $\mathcal O_\star$ and the $2Q$ from the dipole give $3R_Q$. At fixed canonical flux the remaining $\mathcal E_{\rm ph}^2/(2\pi)$ increases $g_{\rm eff}/g$ by $1/(2\pi)$ per unit source. The critical mass increases correspondingly, so $R_\star=3R_Q+c_0/(2\pi)$.

\textit{Matching the lattice density interaction.} We now relate $R_Q(\Lambda)$ to the finite part $b_{\rm fin}$ of the slope measured with the perturbation in Eq.~\eqref{eq:sch-staggered-source}.
Arguello Cruz, Tarnopolsky, and Xin~\cite{Arguello} mapped the critical line for the same density interaction. Denote their coupling by $\lambda_{\rm ACTX}$. With $Z_n=2s_n-1$, their Eqs.~(9) and (13) give an interaction $-\lambda_{\rm ACTX}\sum_n Z_n Z_{n+1}/(8a)$, so $\kappa=-2\lambda_{\rm ACTX}$. The linear coefficient $0.787\,592$ in their Eq.~(39) comes from a polynomial fit to the continuum critical line. To obtain $b_{\rm fin}$ we differentiate at fixed lattice spacing and subtract the logarithm in Eq.~\eqref{eq:sch-density-response} before taking the continuum limit. A numerical comparison would require the same mass subtraction, including its finite part, as well as the conversion of the coupling.

The lattice slope includes more than the response to $Q$. At low momentum, the difference of direct and exchange forward vertices is $V(0)-V(\pi/a)=\kappa$ for $V(k)=(\kappa/2)\cos(ak)$, giving precisely $\kappa Q$. Above $\Lambda$, the same interaction renormalizes both the mass and the velocity. The mass logarithm reflects the change in the scaling dimension of $\bar\psi\psi$ induced by the current-current interaction~\cite{Cherman}. The mass kernel $V(k)+V(k+\pi/a)-2V(\pi/a)=\kappa$ gives an occupied-band integral $\int_{a\Lambda}^{\pi/2}dt/\sin t=\ln\cot(a\Lambda/2)$. The resulting mass factor is $1+(\kappa/2\pi)\ln[2/(a\Lambda)]$, while diagonal exchange changes the velocity to $1+\kappa/(2\pi)$ in the matching limit.

Dividing the mass ratio by the square root of the velocity gives a net shift $c_0\kappa\{\ln[2/(a\Lambda)]-1/2\}/(2\pi)$ from the modes above $\Lambda$. The lattice critical mass must compensate this shift and follow the change $\kappa R_Q$ in the low-energy critical ratio. Subtracting the logarithm in Eq.~\eqref{eq:sch-density-response} and taking $z\to0$ therefore gives
\begin{equation}
 R_Q(\Lambda)=b_{\rm fin}+\frac{c_0}{2\pi}
       \left[\ln2-\ln(\Lambda/g)-\tfrac12\right].
 \label{eq:sch-density-match}
\end{equation}
On substituting $R_\star=3R_Q+c_0/(2\pi)$ and Eq.~\eqref{eq:sch-density-match} into Eq.~\eqref{eq:sch-single-at-scale}, the terms proportional to $\ln(\Lambda/g)$ cancel. In units of $c_0/(768\pi^2)$ the finite contributions from the hard modes, the mass and velocity matching of the density interaction, and the electric energy add up to $(72\ln2-29)-72\ln2+36-24=-17$. The remaining terms are $-3c_0^3/(64\pi)$ from the parameter shifts and $-3b_{\rm fin}/(16\pi)$ from the density response. Together they give Eq.~\eqref{eq:sch-single-log} in Sec.~\ref{sec:prd-schwinger-staggered}.
\par\endgroup

\section{Matching the Wilson Hamiltonian}\label{app:prd-wilson}
The Wilson term affects the critical mass through the velocity of the light fermion, its coupling to the electric flux, and the mass generated by short-distance exchange. After calculating these effects in a common prescription, we compare the bare and subtracted critical masses. We determine the additive shift from the zero of the electric field. We then derive the next logarithm under additional matching assumptions and give the finite second-order term. Appendix~\ref{app:wilson-numerics} describes the numerical tests.

\textit{Continuum fields.} With $\phi_n\propto e^{ikn}$ and $k=\pi+pa$, the free part of Eq.~\eqref{eq:wilson-hamiltonian} becomes $\int dp\,\psi_p^\dagger h(p)\psi_p/(2\pi)$ with
\begin{equation}
 h(p)=\alpha\,s(p)+\beta\,\mathcal M(p),\qquad
 s(p)=\frac{\sin pa}{a},\qquad
 \mathcal M(p)=m_{\rm lat}+\frac ra(1-\cos pa),
 \label{eq:wilson-dispersion}
\end{equation}
where $\alpha=\gamma^0\gamma^1=\sigma_y$ and $\beta=\gamma^0=\sigma_x$. Let $\tau=i\alpha\beta=\sigma_z$. We use the charge density $\rho=\psi^\dagger\psi$ measured relative to the neutral sea, the current $J=\psi^\dagger\alpha\psi$, the pseudoscalar $T=\psi^\dagger\tau\psi$, the densities $n_R$ and $n_L$ of the components with $\alpha=\pm1$, $Q=n_Rn_L$, and the flux $L_{\rm el}(x)=\theta/(2\pi)+\int^x\rho$. In the chiral basis of Appendix~\ref{app:prd-staggered-fields}, $T=-P_{\rm el}$. To first order in $a$,
\begin{equation}
 H=\int\left[\psi^\dagger(-i\alpha\partial_x)\psi+m_{\rm lat}\psi^\dagger\beta\psi
 +\frac{ra}{2}\,\partial_x\psi^\dagger\beta\,\partial_x\psi+\frac{g^2}{2}L_{\rm el}^2\right]+O(a^2).
 \label{eq:wilson-first-order}
\end{equation}

\textit{Canonical transformation.} Write $m=m_{\rm lat}$ and let $G=c\int\psi^\dagger\tau(-i\partial_x)\psi$ with $c=-ra/4$. For the one-body matrices, $i[c\tau p,\alpha p+\beta m]=2c\beta p^2-2cm\alpha p$, so $e^{iG}He^{-iG}$ removes the Wilson term and multiplies the kinetic term by $1+ram/2$. Since $[G,L_{\rm el}(y)]=icT(y)$, the electric energy produces a dipole term. Writing the transformed Hamiltonian explicitly to first order in $a$, we obtain
\begin{equation}
 e^{iG}He^{-iG}=\int\left[\left(1+\frac{ram}{2}\right)\psi^\dagger(-i\alpha\partial_x)\psi
 +m\,\psi^\dagger\beta\psi+\frac{g^2}{2}L_{\rm el}^2\right]+\frac{rag^2}{4}\int L_{\rm el}T + O(a^2),
 \label{eq:wilson-dipole-form}
\end{equation}
with the product $L_{\rm el}T$ symmetrized. Rescaling $x$ by $v=1+ram/2$ keeps the kinetic and mass terms and multiplies the electric energy by $v$. The ratio that determines criticality is therefore
\begin{equation}
 \frac{m}{g\sqrt v}=u\left(1-\frac{rzu}{4}\right)+O(z^2),\qquad u=\frac mg .
 \label{eq:wilson-velocity}
\end{equation}
The exchange term in Eq.~\eqref{eq:wilson-dipole-form} on the filled band reproduces the mass that the Wilson term generates at small momenta, with the same coefficient and sign. At zero mass the transformed Hamiltonian gives the mass shift in Eq.~\eqref{eq:wilson-mass-shift}, as derived below.

We can also compare the background-field energy with the free Wilson calculation. To second order in the flux offset, the factor multiplying $g^2a(\theta/2\pi)^2/2$ per site is $1-2z^2\Pi_{\rm W}$ with $\Pi_{\rm W}=1/(12\pi M^2)-r/(12\pi M)+O(\ln M)$ and $M=ma$. At $M=10^{-4}$ the lattice integral gives $(12\pi M^2\Pi_{\rm W}-1)/(Mr)=-0.99958$, $-0.99956$ and $-0.99921$ for $r=0.5$, $1$ and $2$, respectively, approaching the predicted limit $-1$.

\textit{Reduction of the dipole term.} The Heisenberg equations of the continuum Hamiltonian are $\partial_t\rho+\partial_xJ=0$ and $\partial_tJ+\partial_x\rho=-2mT+(g^2/\pi)L_{\rm el}$. The last term is the axial anomaly. With $\rho=\partial_x L_{\rm el}$ and $J=-\partial_t L_{\rm el}$ the second equation reads $2mT=(g^2/\pi)L_{\rm el}+(\partial_t^2-\partial_x^2)L_{\rm el}$. We multiply by $L_{\rm el}$ and integrate by parts. Total time derivatives have zero expectation value in an energy eigenstate. For first-order energy shifts we thus obtain
\begin{equation}
 2m\int L_{\rm el}T=4\int Q+\frac{g^2}{\pi}\int L_{\rm el}^2 .
 \label{eq:wilson-dipole-reduction}
\end{equation}
We define local products by restricting each fermion momentum to lie within $\Lambda$ of the Dirac point, with $g,m\ll\Lambda\ll1/a$. To check whether Eq.~\eqref{eq:wilson-dipole-reduction} needs a contact term proportional to $m\bar\psi\psi$, we compare its two sides for free massive fermions. For every $m$ and $\Lambda$ we find $m\langle L_{\rm el}T\rangle=2\langle Q\rangle_{\rm conn}=-m^2I^2/2$, where $I=\int_{-\Lambda}^{\Lambda}dk/(2\pi E_k)$. Thus no additional mass term is needed in this prescription. This is the same identity used in Sec.~\ref{sec:prd-schwinger-staggered}.

At $m=c_0g$, in units $g=1$, a term $h\int L_{\rm el}T$ is therefore the interaction $(2h/c_0)Q$ together with $\epsilon L_{\rm el}^2/(2\pi)$, $\epsilon=h/c_0$. The latter raises $g^2$ by the factor $1+\epsilon/\pi$ and the critical ratio by $c_0\epsilon/(2\pi)$. With $R_Q$ from Eq.~\eqref{eq:sch-density-match},
\begin{equation}
 R_h(\Lambda)\equiv\frac{\partial u_{\rm c}}{\partial h}
 =\frac{2}{c_0}R_Q(\Lambda)+\frac1{2\pi}
 =\frac{2b_{\rm fin}}{c_0}+\frac1\pi\left[\ln2-\ln(\Lambda/g)\right]
 =-\frac1\pi\left[\ln\frac{2\Lambda}{\mu}+\mathcal D\right],
 \label{eq:wilson-dipole-response}
\end{equation}
where $\mu=g/\sqrt\pi$ and $\mathcal D$ is defined below Eq.~\eqref{eq:subtracted-slope}.

\textit{Short-distance modes.} At first order in $g^2$, the short-distance contribution comes from the exchange diagram with internal momentum above $\Lambda$. We keep the full lattice dispersion. We use $V_a(k)=1/\hat k^2$, where $\hat k=(2/a)\sin(ka/2)$, and write $E(k)=[s(k)^2+\mathcal M(k)^2]^{1/2}$. At zero external momentum and $m_{\rm lat}\to0$ the light modes acquire the mass
\begin{equation}
 \delta m(\Lambda)=\frac{g^2}{2\pi}\int_\Lambda^{\pi/a}dk\,\frac{\mathcal M(k)}{\hat k^2E(k)}
 =\frac{g^2ra}{4\pi}\left[\ln\frac{4}{r\Lambda a}+O((\Lambda a)^2)\right].
 \label{eq:wilson-hard-mass}
\end{equation}
With $t=\tan(ka/2)$ the integral without its prefactor is $(ra/2)\int_{\tan(\Lambda a/2)}^\infty dt/[t\sqrt{1+r^2t^2}]=(ra/2)\operatorname{arsinh}[\cot(\Lambda a/2)/r]$. At order $g^2a$ the hard exchange adds a mass to the light-fermion Hamiltonian.

\textit{Additive mass shift from the electric field.} The bulk electric field is determined by the vacuum energy density $\varepsilon$ through $\langle L_{\rm el}\rangle=(2\pi/g^2)\partial\varepsilon/\partial\theta$. In the massless continuum model an axial rotation removes $\theta$. For a parity-even perturbation $\mathcal V$ composed of operators of axial charge $\pm2$, this rotation gives $\varepsilon(\theta)=\varepsilon_0+\cos\theta\,\langle\mathcal V\rangle_0+O(\mathcal V^2)$, with the expectation value taken at $\theta=0$. Thus for any $\sin\theta\ne0$ a zero of the field imposes the same condition $\langle\mathcal V\rangle_0=0$ to first order.

As $m\to0$, Eq.~\eqref{eq:wilson-dipole-form} gives $\mathcal V=[m_{\rm lat}+\delta m(\Lambda)]\bar\psi\psi+(rag^2/4)L_{\rm el}T$. In bosonized variables $L_{\rm el}=\varphi/\sqrt\pi$, $\bar\psi\psi=-K\cos(2\sqrt\pi\varphi)$, and $T=-K\sin(2\sqrt\pi\varphi)$. Hence $\langle L_{\rm el}T\rangle_0=2\langle\varphi^2\rangle\langle\bar\psi\psi\rangle_0$, with $\langle\varphi^2\rangle=\operatorname{arsinh}(\Lambda/\mu)/(2\pi)$ for boson momenta below $\Lambda$. For $\Lambda\gg\mu$ the zero-field condition reduces to
\begin{equation}
 m_{\rm lat}=-\delta m(\Lambda)-\frac{rag^2}{4\pi}\ln(2\Lambda/\mu).
\end{equation}
The two terms have opposite dependence on $\ln\Lambda$. Their sum gives Eq.~\eqref{eq:wilson-mass-shift} with $m_{\rm add}=-m_{\rm lat}$. A direct evaluation of the Wilson term in Eq.~\eqref{eq:wilson-first-order} using a smooth separation of short and long distances in $V_a(k)$ gives the same result.

We checked Eq.~\eqref{eq:wilson-mass-shift} at $r=1$ and $\theta=\pi/2$ with DMRG on open chains of length $gL=40$ at 15 spacings from $ga=1$ to $0.04$. We fit the symmetrized electric field at three distances from the chain center to a constant plus a hyperbolic cosine. We vary the bare mass until the fitted constant vanishes. The difference between the numerical shift and Eq.~\eqref{eq:wilson-mass-shift} falls from $3.3\%$ at $ga=1$ to $0.015\%$ at $ga=0.04$. Fits of $z[A\ln(1/z)+B]$ with higher-order terms give $A$ and $B$ within $(0.4\pm2.6)\times10^{-6}$ and $(-2\pm12)\times10^{-6}$ of the derived values. These uncertainties are fit uncertainties and depend on the forms tried.

\textit{Bare critical mass at order $z$.} We now return to $\theta=\pi$ and write $u=m_{\rm lat,c}/g$. On the left of the criticality condition we include the mass $\delta m(\Lambda)$ generated by exchange and the velocity factor in Eq.~\eqref{eq:wilson-velocity}. On the right we include the shift of the critical ratio due to the dipole source $h=rz/4$. To first order this gives
\begin{equation}
 \left[u+\frac{rz}{4\pi}\ln\frac{4}{r\Lambda a}\right]\left(1-\frac{rzu}{4}\right)
 =c_0+\frac{rz}{4}R_h(\Lambda).
 \label{eq:wilson-order-z}
\end{equation}
We write $\ln(\Lambda a)=\ln z+\ln(\Lambda/g)$ and substitute $R_h(\Lambda)$ from Eq.~\eqref{eq:wilson-dipole-response}. Expressing $R_h(\Lambda)$ in terms of $b_{\rm fin}$ cancels the terms proportional to $\ln(\Lambda/g)$ and gives $w_1$ in Eq.~\eqref{eq:wilson-coefficients}. Using the equivalent expression in terms of $\mathcal D$ gives $u_{\rm c}^{\rm W}=c_0-{m_{\rm add}}/g+Krz+O(z^2\ln z)$, or Eq.~\eqref{eq:wilson-renormalized}. This separates the mass generated by the dipole at zero mass from its additional effect at criticality through $\mathcal D$.

\textit{Order $z^2\ln z$.} We now match in the original fermion basis. Let $\ell_h=\ln[1/(\Lambda a)]$ and $\ell_s=\ln(\Lambda/g)$ denote the logarithms from momenta above and below $\Lambda$, respectively, so $\ell_h+\ell_s=\ln(1/z)$. At fixed $\Lambda$ the low-energy criticality condition depends on the matched mass $m_{\rm lat}+\delta m(\Lambda)$. We solve for this combination before converting back to $m_{\rm lat}$. This absorbs repeated insertions of the leading additive logarithm in Eq.~\eqref{eq:wilson-hard-mass}. The one-loop exchange and polarization integrals give the following logarithms at order $a^2$.
\begin{equation}
 \frac{\delta m}{m}=\frac{z^2}{2\pi}\left(\frac14-\frac{3r^2}{8}\right)\ell_h,\qquad
 \frac{\delta v}{v}=-\frac{r^2z^2}{8\pi}\ell_h,\qquad
 \frac{\delta g^2}{g^2}=-\frac{r^2z^2}{16\pi}\ell_h .
 \label{eq:wilson-hard-logs}
\end{equation}
The mass and velocity terms follow by differentiating exchange with respect to the bare mass and the external momentum, respectively. For example, $\partial_m(\mathcal M/E)=s^2/E^3$. For polarization the integrand is proportional to the squared derivative of the band angle divided by $E$. In the variable $t=\tan(ka/2)$, write $D=(1+r^2t^2)^{1/2}$. The three dimensionless kernels, including the measure, are
\begin{equation}
 \frac{1+t^2}{4t^3D^3}\,dt,\qquad
 -\frac{r^2(1+t^2)}{4tD^3}\,dt,\qquad
 \frac{r^2(1+t^2)^2}{32\pi tD^5}\,dt .
 \label{eq:wilson-hard-kernels}
\end{equation}
The $dt/t$ terms in Eq.~\eqref{eq:wilson-hard-kernels}, multiplied respectively by $z^2/(2\pi)$, $z^2/(2\pi)$ and $-2z^2$, give Eq.~\eqref{eq:wilson-hard-logs}. The Hartree term vanishes in the neutral bulk. In the bare critical mass the combination $c_0[\delta g^2/(2g^2)+\delta v/(2v)-\delta m/m]$ gives $c_0z^2\ell_h(3r^2-4)/(32\pi)$.

\textit{Power counting for the hard logarithms.} We keep $r>0$ fixed and assume a local expansion of the hard contributions, analytic in $m$ and $g^2$ at fixed $\Lambda$. At order $a^2$ the tree contributions are the cubic term in the dispersion and the $a^2/12$ term in $V_a(k)$. At one loop the scalar mass correction, the term linear in spatial momentum, and the density polarization give the three terms in Eq.~\eqref{eq:wilson-hard-logs}. Conservation of charge fixes the uniform density vertex. The first spatial derivative of the density source in the one-loop exchange correction has an integrand proportional to $ra/k^3$ at small $ka$. The next term, proportional to $ra^3/k$, gives a logarithm at order $a^3$. A local four-fermion vertex from two hard Coulomb exchanges carries $g^4$ and first has a logarithm at order $a^4$ by dimension counting.

At $n$ loops, a short-distance contribution $g^{2n}a^jm^i\Lambda^s$ to the critical mass has mass dimension one if $j=2n+i+s-1$. A two-loop contribution with $s=0$ starts at $j=3$ since $i\ge0$. This count applies to local coefficients after subtracting the subgraphs with low momenta. We assume that regions with both high and low momenta are reproduced by insertions of the lower-order matched Hamiltonian. For example, the mass-independent hard shift belongs in the mass of the retained modes before solving the critical condition. Iterating it with the multiplicative mass term of Eq.~\eqref{eq:wilson-hard-logs} gives a correction of order $z^3\ell_h^2$. With this separation and a smooth critical surface at fixed $\Lambda/g$, scale independence combines $\ell_h$ and $\ell_s$ into $\ln(1/z)$ and gives Eq.~\eqref{eq:wilson-coefficients}, with a single logarithm at order $z^2$.

\textit{Mass shift through second order.} At fixed $\theta_{\rm ref}$, first tune the scalar source to cancel the order-$a$ contribution to the electric field. The remaining first-order insertions carry axial charges $\pm2$ in the massless continuum theory. Rotating to $\theta=0$ puts the angle in the phases of these insertions. Two insertions then give a constant and a term proportional to $\cos(2\theta_{\rm ref})$ in the vacuum energy. The derivative of both terms vanishes at $\theta_{\rm ref}=\pi/2$. The tree operators of order $a^2$ preserve axial charge. At one loop, mass-independent derivative bilinears with spin matrices $\beta$ or $\tau$ multiplying $-i\partial_x$ are odd under time reversal. A scalar or pseudoscalar density differentiated in space integrates to zero, and multiplying the derivative by powers of the flux cannot make it even under both parity and charge conjugation. These symmetries relate the two Hamiltonians at opposite $\theta$. An additive local mass of order $g^3a^2$ would violate analyticity in $g^2$ of the hard matching. The multiplicative exchange correction starts at order $z^3\ln^k z$ on the branch where $m_{\rm lat}/g=O(z\ln(1/z))$. The resulting mass subtraction at $\theta_{\rm ref}=\pi/2$ is given through order $z^2$ by Eq.~\eqref{eq:wilson-mass-shift}.

The angular dependence of the two dipole insertions can be checked in the massless boson theory. After the first-order mass adjustment the perturbation is proportional to $:\!\varphi\sin(2\sqrt\pi\,\varphi+\theta_{\rm ref})\!:$, normal ordered at boson mass $g/\sqrt\pi$. Contracting the two insertions with equal axial charge gives
\begin{align}
 \frac{\delta m_{{\rm add},L_{\rm el}T,L_{\rm el}T}}{g}
 &=-\frac{e^{\gamma_{\rm E}} r^2z^2}{32\pi^{3/2}}\cos\theta_{\rm ref}
   \int_0^\infty dt\,tK_0(t)[1-2K_0(t)]e^{-2K_0(t)}\\
 &=-0.003\,098\,02\,r^2z^2\cos\theta_{\rm ref},
\end{align}
where $K_0$ is the modified Bessel function. At $r=1$, the measured coefficient of $z^2\cos\theta_{\rm ref}$ approaches $-0.00310$ as $z$ decreases.

\textit{Finite part at order $z^2$.} Let $I_m,I_v,I_g$ be the integrals of the three kernels in Eq.~\eqref{eq:wilson-hard-kernels}, with $t\ge\tan(\Lambda a/2)$. Holding the cutoff on internal fermion momentum fixed puts the external-momentum derivative in the velocity integral on $V_a(k)$. Integrating by parts adds the dimensionless boundary value $V_a(\Lambda)s(\Lambda)/[a^2E(\Lambda)]$ to $I_v$. The resulting integral is
\begin{equation}
 I_v^{\rm f}=I_v+\frac{1}{(\Lambda a)^2}+\frac{1}{12}-\frac{r^2}{8}
 +O((\Lambda a)^2).
\end{equation}
The power term cancels the corresponding term in $I_m$ in the critical mass. With $H=\ln[4/(r\Lambda a)]$, expanding the integrals gives
\begin{equation}
 c_0 z^2\left[\frac{I_v^{\rm f}}{4\pi}-I_g-\frac{I_m}{2\pi}\right]
 =c_0z^2\left[\frac{3r^2-4}{32\pi}H+\frac{10-8r^2-2/r^2}{96\pi}\right]
 +O(z^2(\Lambda a)^2).
\end{equation}
The $1/r^2$ term comes from the polarization near the heavy Wilson branch.

The cubic dispersion is common to the Wilson and staggered fermions. The Wilson contact term for the retained modes is $g^2a^2\rho^2/24$. The staggered action also has $g^2a^2S^2/8$ with $S=\bar\psi\psi$ (Appendix~\ref{app:prd-staggered-leading}). At coincident points, $\rho^2=2Q+(\Lambda/\pi)\rho$ and $S^2=-2Q+(\Lambda/\pi)\rho$, with $\rho=\psi^\dagger\psi$ before subtracting the background. The terms linear in $\rho$ shift all energies equally within a charge sector. The Wilson source for $Q$ therefore exceeds the staggered source by $z^2/4$. In the fermion cutoff the staggered hard mass and velocity kernels integrate to $1/[2(\Lambda a)^2]-1/12$ and $1/(\Lambda a)^2-1/6$, respectively, up to terms vanishing as $\Lambda a\to0$. Their combination cancels in the critical mass. Away from the Fermi points the massless staggered eigenvectors are constant, so the small-momentum density vertex gives no hard polarization at this order. It follows that the contribution of the cubic dispersion and the Wilson contact term is $z^2[c_2+R_Q(\Lambda)/4]$.

The remaining term comes from applying the Wilson bilinear twice in the retained theory. In units $g=1$, let $q_{\rm c}(h;\lambda)$ be the critical mass at $\theta=\pi$ with a source $(h/2)\int dx\,\psi^\dagger\beta(-\partial_x^2)\psi$ and a fermion momentum cutoff $\lambda=\Lambda/g$. Define the finite response
\begin{equation}
 \mathcal B=\lim_{\lambda\to\infty}
 \left[\left.\frac12\frac{\partial^2 q_{\rm c}(h;\lambda)}{\partial h^2}\right|_{h=0}
       -\frac{3c_0}{32\pi}\ln\lambda\right].
\end{equation}
The hard contribution and $R_Q(\Lambda)$ in Eq.~\eqref{eq:sch-density-match} fix this subtraction. With $h=rz$, combining the terms gives
\begin{align}
 w_2(r)={}&c_0\left[\frac{3r^2-4}{32\pi}\ln\frac{4}{r}
                       +\frac{10-8r^2-2/r^2}{96\pi}\right]\nonumber\\
          &+c_2+\frac{b_{\rm fin}}4
               +\frac{c_0}{8\pi}\left(\ln2-\frac12\right)+r^2\mathcal B .
 \label{eq:wilson-finite-quadratic}
\end{align}
Here $c_2=c_0^3/16+c_0/(32\pi)$ is the staggered coefficient in Eq.~\eqref{eq:sch-c2}. A measurement of the curvature of $q_{\rm c}(h;\lambda)$ with the indicated subtraction would determine $\mathcal B$ independently.

\textit{Third-order leading logarithm.} Iterating the hard matching gives a candidate $z^3\ln^2 z$ term. Write $A_m'=(1/4-3r^2/8)/(2\pi)$ for the coefficient of the fractional mass correction in units of $z^2\ell_h$. In the same units the change in the Wilson bilinear has coefficient $c_w=A_m'$, from the second external-momentum derivative of the scalar exchange. The coefficients for the velocity and $g^2$ are $c_v=-r^2/(8\pi)$ and $c_g=-r^2/(16\pi)$. The density vertex contributes an additional dipole term $c_d g^4ra^3\ell_h\int L_{\rm el}T$ with $c_d=(4-3r^2)/(64\pi)$. This last coefficient follows from the term proportional to $1/k$ in $V_a(k)(\partial_k\eta)/E(k)$, where $\tan\eta=\mathcal M/s$ is the Wilson band angle. The dipole generated by the Wilson bilinear carries the relative correction $(c_g+c_w-c_v)z^2\ell_h$. Integrating the mass flow and converting back to the bare mass then gives
\begin{equation}
 \mathcal A(r)=\frac{r}{8\pi}(c_w-A_m'+c_g-c_v+4c_d)
              =\frac{r(2-r^2)}{64\pi^2}
\end{equation}
as the coefficient of $z^3\ln^2 z$ in $m_{\rm add}/g$ and $-\mathcal A(r)$ in $u_{\rm c}^{\rm W}$. These contributions cancel in their sum. Fits to $m_{\rm add}$ at $r=1$ with higher-order logarithms give about $0.00159$ for this coefficient, compared with $\mathcal A(1)=0.001\,583$. In fits to the bare critical masses at $r=2$, the fitted cubic logarithm is sensitive to the terms of order $z^4$ and higher. We retain the general remainder in Eq.~\eqref{eq:wilson-renormalized}.

\textit{Regime.} We take the bulk limit and then $a\to0$ for one flavor at fixed $r>0$, with $g,|m|\ll\Lambda\ll1/a$ and $ga\ll2r$. The mass direction is assumed to cross a smooth critical surface transversely. We determine the critical mass at $\theta=\pi$ and define the mass subtraction at $\theta_{\rm ref}=\pi/2$.

\section{Wilson spectra and extrapolations}\label{app:wilson-numerics}
\subsection{Bare critical masses and the correction for short chains}

\textit{Finite-chain spectrum.} The flux outside the open chain is $1/2$ at both ends. The Ising order parameter therefore has the same fixed boundary condition at each end, giving critical gaps in the ratios $2:3:4:\cdots$. We locate each pseudocritical mass with the condition $F_L=0$ of Sec.~\ref{sec:prd-schwinger}. Its leading finite-length shift is proportional to $(gL)^{-3}$ (Appendix~\ref{app:prd-schwinger-length}).

At $r=1$ the Hamiltonian~\eqref{eq:wilson-hamiltonian} describes a nearest-neighbor fermion chain with alternating hopping. We use two-site DMRG with $U(1)$ symmetry and discarded weight at most $10^{-10}$ per bond. Reducing the threshold to $10^{-11}$ or $10^{-12}$ shifts the pseudocritical mass by at most $1.3\times10^{-8}$ at $ga=0.25$ and $0.16$, and by up to $6\times10^{-8}$ at $ga=0.1$. For each excited state we penalize overlap with the lower states. On four to six sites the three lowest levels agree with exact diagonalization to $6\times10^{-14}$.

\textit{Extrapolation in length.} We use $gL=24$, $32$, $40$, $60$, $80$, and $100$, stopping at $60$ for $ga=0.125$, $0.1$, and $0.08$. At each spacing we fit $c+A(gL)^{-3}+B(gL)^{-4}$ over several length ranges. We also fit two extensions, adding either $C(gL)^{-5}$ or $B'(gL)^{-4}\ln(gL)$. We take the mean of the two four-parameter intercepts on the widest usable range and assign half the spread of all fits as the extrapolation uncertainty. Applied to the staggered pseudocritical masses at $ga=0.25$ and $gL=24$, $40$, $60$, $80$, and $100$, this rule reproduces the known infinite-length value to $1.4\times10^{-7}$.

\textit{Correction for the three finest spacings.} To estimate the effect of stopping at $gL=60$, we first omit all longer chains at the nine spacings where they are available. This raises the extrapolated $u_{\rm c}^{\rm W}$ by $1.4\times10^{-6}$ to $3.4\times10^{-6}$. Across the nine spacings, the change in the infinite-length intercept on omitting the long chains is proportional to the fitted $(gL)^{-3}$ amplitude $A$ to within $15\%$. For each of the three finest spacings we therefore rescale the shift measured at $ga=0.16$ by the corresponding ratio of amplitudes $A$ and subtract it from $u_{\rm c}^{\rm W}$. The signed corrections at $z=0.125,0.1,0.08$ are $(-1.352,-1.320,-1.296)\times10^{-6}$, respectively. We add 30\% of each correction's magnitude in quadrature to the uncertainty. Table~\ref{tab:wilson-roots} gives the corrected critical masses.

\begin{table}[tb]
\caption{Infinite-chain bare critical mass $u_{\rm c}^{\rm W}$ in units of $g$ for Wilson fermions at $r=1$. The uncertainty combines the extrapolation and truncation errors. The last column subtracts the terms through order $z$ of Eq.~\eqref{eq:wilson-critical-mass}, $c_0+(r/4\pi)z\ln z+w_1z$ with the derived $w_1$. At $ga\le0.125$ the value includes the correction for the missing chains beyond $gL=60$ described in the text.}
\label{tab:wilson-roots}
\begin{ruledtabular}
\begin{tabular}{ccc}
$ga$ & $u_{\rm c}^{\rm W}$ & $10^6\times$ residual\\
\hline
1 & 0.189\,523\,9(18) & $-20941$\\
0.8 & 0.206\,742\,7(13) & $-14135$\\
0.625 & 0.224\,172\,9(10) & $-9076$\\
0.5 & 0.238\,388\,44(85) & $-6043$\\
0.4 & 0.251\,149\,05(72) & $-4005$\\
0.32 & 0.262\,508\,43(67) & $-2644$\\
0.25 & 0.273\,540\,66(53) & $-1664$\\
0.2 & 0.282\,231\,56(59) & $-1092$\\
0.16 & 0.289\,813\,78(53) & $-716$\\
0.125 & 0.297\,038\,68(58) & $-448$\\
0.1 & 0.302\,632\,49(56) & $-292$\\
0.08 & 0.307\,440\,33(70) & $-190$\\
\end{tabular}
\end{ruledtabular}
\end{table}

The last column of Table~\ref{tab:wilson-roots} isolates the terms beyond order $z$. Dividing the residual by $z^2$ and subtracting $w_{2L}\ln z$ gives values between $-0.0220$ and $-0.0209$ over the entire range. Without the logarithmic subtraction the ratio moves from $-0.0209$ to $-0.0297$.

We also estimate $w_1$ from neighboring spacings after removing both logarithms. The estimates approach the prediction from below, cross it near $ga=0.3$, and lie $7.5\times10^{-5}$ to $8.8\times10^{-5}$ above it for the four finest pairs, where the numerical uncertainty reaches $5\times10^{-5}$. For the global fits quoted in Sec.~\ref{sec:prd-schwinger-wilson} we use five or six forms for the corrections and seven upper limits on $ga$. We average as in Sec.~\ref{sec:prd-fit-average}, with $n_j$ the number of omitted spacings.

\textit{Sensitivity to the missing lengths.} We multiply the three signed corrections by a common factor $t$, holding their assigned uncertainties fixed to isolate the effect of changing the central values. At each $t$ we repeat the fit selection and weighting for $w_1$, fixing the coefficients of $z\ln z$ and $z^2\ln z$ to their predicted values. The last column counts retained fits out of 42.
\begin{center}
\setlength{\tabcolsep}{8pt}
\begin{tabular}{@{}crrc@{}}
\toprule
$t$ & $w_1$ & $10^5(w_1-w_1^{\rm derived})$ & Fits \\
\midrule
$0$ & $-0.122\,974(42)$ & $+11.82$ & 25 \\
$0.7$ & $-0.123\,019(44)$ & $+7.35$ & 25 \\
$1$ & $-0.123\,040(46)$ & $+5.30$ & 24 \\
$1.3$ & $-0.123\,059(49)$ & $+3.34$ & 23 \\
\bottomrule
\end{tabular}
\end{center}
The $30\%$ variation moves the mean by less than half its reference fit uncertainty. Omitting the correction altogether moves it by $6.5\times10^{-5}$, larger than that uncertainty. The test at this precision therefore depends on the extrapolation beyond $gL=60$.

\textit{Other values of $r$.} For $r\neq1$ the chain also couples modes three places apart with hopping amplitude $(r-1)/(2a)$. At $r=0.5$ and $2$ we use the same fit rules with $gL=100$ down to $ga=0.2$ and $0.16$, respectively, and the short-chain correction below those spacings. For $r=2$ and $ga=0.0625$ all four lengths use a discarded-weight cutoff of $10^{-11}$.

At $r=2$, neighboring spacings between $ga=0.2$ and $0.1$ give estimates of $w_1$ about $5.2\times10^{-4}$ above its derived value. We predicted the bare critical masses at $ga=0.08$ and $0.0625$ with two fits. The first uses all eleven spacings with $ga\ge0.1$, fixes $w_1$ and includes third-order logarithms. The second fits a cubic remainder over $0.1\le ga\le0.25$ and shifts $w_1$ by $+6.4\times10^{-4}$.

The differences between the measured and predicted critical masses are $(+0.03,-1.30)\times10^{-6}$ for the first fit and $(-2.72,-6.47)\times10^{-6}$ for the second. Including the covariance of each pair of predictions and treating the numerical errors at the two spacings as independent and Gaussian gives nominal $p$-values of $0.085$ and $1.1\times10^{-9}$, respectively.

The two finest lattices favor the prediction with the derived $w_1$ and third-order logarithms. Fitting all thirteen spacings with third-order logarithms and $w_1$ free gives $w_1-w_1^{\rm derived}=(-4.3\pm2.1)\times10^{-5}$, or $(-4.1\pm2.3)\times10^{-5}$ with a common short-chain error at the four finest spacings.

\textit{Joint test of the finite quadratic term.} We fit the corrected bare critical masses at $r=0.5,1,2$ with $c_0$, $w_1$ and the coefficients of $z\ln z$ and $z^2\ln z$ fixed. We use the corresponding uncertainties as diagonal weights and allow separate higher-order coefficients at each $r$. With $z\le0.32$ and remainders $z^3$, $z^3\ln z$, and $z^4$, the common response in Eq.~\eqref{eq:wilson-finite-quadratic} is $\mathcal B=-0.00712(16)$ with $\chi^2=3.5$ for 11 degrees of freedom. The error in parentheses is from this fit. Replacing $w_2(r)$ by a constant plus a term proportional to $r^2$, with the same remainders, gives $\chi^2=253$ for 10 degrees of freedom. This comparison tests the calculated $r$ dependence with the lower-order coefficients fixed.

Changing the upper limit on $z$ between $0.25$ and $0.4$, or using $z^3\ln^2 z$ in place of $z^4$, gives central estimates of $\mathcal B$ between $-0.00723$ and $-0.00657$. Fixing the bare cubic double logarithm to $-\mathcal A(r)$ in the reference fit gives $\mathcal B=-0.00735(16)$ with $\chi^2=3.7$ for 11 degrees of freedom. The spread across these fits is larger than the conditional error of the reference fit. At $r=1$, the two reference fits give $w_2=-0.01949(16)$ and $-0.01972(16)$, respectively. Both are consistent with the estimate obtained by fitting $r=1$ alone.

\subsection{Fits to the subtracted critical mass}\label{app:subtracted}

At $r=1$ we fit $(m_{\rm r,c}/g-c_0)/z-[c_0/(32\pi)]z\ln z$ using a constant and a linear term. We add either nothing, $z^2$, $z^2\ln z$, both, both with $z^2\ln^2z$, or $z^2$ and $z^3$. The upper limits on $z$ are $1,0.8,0.625,0.5,0.4,0.32,0.25$, with lower limit $0.08$. We use the uncertainties in $m_{\rm lat,c}/g$ divided by $z$ with a floor of $10^{-7}$ before division. We retain 20 of 42 fits with positive degrees of freedom and reduced $\chi^2\le2$. To fit the coefficient of $z^2\ln z$ independently of $c_0$, we include $z\ln z$ in this fit.

The signed corrections to $m_{\rm r,c}/g$ at $z=0.125,0.10,0.08$ are $(-1.352,-1.320,-1.296)\times10^{-6}$. We scale the measured shift at $z=0.16$ by the ratio of coefficients of $(gL)^{-3}$ and include 30\% of each correction in quadrature. Multiplying all three corrections by $0,0.7,1,1.3$ at fixed assigned errors and repeating fit selection gives $K=0.088\,045(57),0.087\,996(53),0.087\,972(55),0.087\,946(58)$, respectively. We treat the additive mass subtraction, determined separately at $gL=40$, as fixed. At $z=0.10$ and $0.25$, increasing $gL$ to 60 or varying the truncation tolerance shifts the subtraction by less than $9\times10^{-9}$. Both uncertainties in $m_{\rm lat,c}/g$ exceed $5\times10^{-7}$. These checks do not bound the error at every spacing.

The reference fit uses the staggered value of $c_0$ both in $m_{\rm r,c}/g-c_0$ and in the coefficient of $z^2\ln z$. Fitting $c_0$ in both places adds the column $1/z+z\ln z/(32\pi)$ to the fit above, with coefficient equal to the change in $c_0$. Of 42 candidates, 23 pass and give $K=0.08785(29)$. Keeping $c_0$ fixed but correlating the 30\% correction errors fully across the three finest spacings gives $0.087\,977(55)$. Freeing the coefficient of $z^2\ln z$ alone gives $0.08805(16)$. Omitting the three corrected points leaves 14 fits. When we infer $b_{4L}$ from the reference Wilson slope, we propagate its fit error with $\partial b_{4L}/\partial K=-3c_0/(8\pi)$ at fixed $c_0$. This test requires no explicit density perturbation at that $c_0$.

Restricting the reference Wilson fits to upper limits no larger than $0.5$, $0.4$, $0.32$ or $0.25$ gives $K=0.087\,948(86)$, $0.08796(12)$, $0.08796(16)$ or $0.08796(21)$, respectively. The fits with different upper limits use many of the same critical masses.

\begin{table}[htbp]
\centering
\caption{Fit uncertainties in $b_{4L}$ in units of $10^{-6}$. Only the weights differ between columns. The logarithmic coefficient for Wilson fermions is $w_{2L}$ in Eq.~\eqref{eq:wilson-critical-mass}. We constrain $c_2$ and the double logarithm in the staggered fit and use Eq.~\eqref{eq:inversion} for Wilson fermions.}
\label{tab:precision}
\begin{tabular}{lrr}
\toprule
Determination & Akaike weights & Equal weights\\
\midrule
Staggered critical masses & 38.7 & 46.1\\
Wilson, $c_0$ and log coefficient fixed & 2.20 & 6.92\\
Wilson, $c_0$ fixed, log coefficient free & 6.46 & 33.3\\
Wilson, $c_0$ free, log coefficient $c_0/(32\pi)$ & 11.7 & 39.9\\
Wilson, $c_0$ and log coefficient free & 54.2 & 222\\
\bottomrule
\end{tabular}
\end{table}
With equal weights and $c_0$ fixed, freeing the Wilson $z^2\ln z$ coefficient raises the uncertainty in $b_{4L}$ from $6.92$ to $33.3$ in units of $10^{-6}$. The staggered fit gives $46.1$ in the same units (Table~\ref{tab:precision}).

\FloatBarrier
\section{Numerical analysis of the staggered chain}\label{app:prd-methods}

\subsection{Density response of the staggered chain}\label{sec:prd-methods-density}
For each spacing and chain length we first locate the pseudocritical mass $m_*$ at $\kappa=0$. We then determine its derivative with respect to the strength $\kappa$ of the density interaction in Eq.~\eqref{eq:sch-staggered-source}.
Write $u_m=m/g$ and $\mathcal G=(E_1-E_0)F_L/g$ [Eqs.~\eqref{eq:finite-gap} and~\eqref{eq:sch-three-level}]. Differentiating $\mathcal G=0$ at $u_m=m_*/g$ gives $b_{\kappa,N}=\partial_\kappa(m_*/g)=-(\partial_\kappa\mathcal G)/(\partial_{u_m}\mathcal G)$. The coefficients of $E_j/g$ in $\mathcal G$ are $w_j=1/2,-3/2,1$ for $j=0,1,2$, respectively. Applying the Hellmann--Feynman theorem to each level gives
\begin{equation}
 b_{\kappa,N}=-\frac{\sum_{j=0}^2 w_j\langle j|\partial_\kappa H|j\rangle}
                      {\sum_{j=0}^2 w_j\langle j|\partial_{u_m} H|j\rangle}.
 \label{eq:sch-density-hf}
\end{equation}
Here $|j\rangle$ are the eigenstates at the unperturbed pseudocritical mass. Thus we need no new diagonalization at nonzero $\kappa$. On chains with $N=8,10,12$ the derivative agrees to within $10^{-9}$ with finite differences of the pseudocritical masses from exact diagonalization.

We use 165 chains at $\theta=+\pi$ with discarded weight $10^{-12}$, covering 21 spacings in $0.03\le z\le0.5$. At each spacing we extrapolate $b_{\kappa,N}$ to infinite length, $gL=Nz\to\infty$, to obtain $b_\kappa(z)$. At 19 spacings we have the full range of lengths and fit inverse powers $(gL)^{-3}$ through $(gL)^{-6}$ starting near $gL=40$. At $z=0.04$ and $0.03$ the longest chains reach only $gL=100$ and 60, respectively. To estimate the bias in $b_\kappa(z)$, we apply each length cap to the data at the 19 spacings with longer chains. We measure how each cap changes the infinite-length intercept and extrapolate that change linearly in $\ln z$. As a boundary check, we also use 26 chains at $\theta=-\pi$. The extrapolated slopes at three spacings agree with those at $+\pi$ to about $10^{-7}$.

We next subtract $c_0\ln z/(2\pi)$ from $b_\kappa(z)$, using $c_0=0.333\,557\,412\,8$. We fit the remainder to a constant plus $z^2$ times a quadratic polynomial in $\ln z$. Using the fitted $c_0$ of Eq.~\eqref{eq:sch-bulk-result} in the subtraction changes the intercept by $2.2\times10^{-10}$. We vary the largest spacing and test additional powers and logarithms. Omitting the two spacings with shorter chains, $z=0.03$ and $0.04$, changes the intercept by $3.3\times10^{-8}$ and increases its fit uncertainty from $2.0\times10^{-7}$ to $2.5\times10^{-6}$.

We quote $b_{\rm fin}=-0.063\,875\,5(30)$, where the uncertainty covers these variations and those of the length fits. Propagating it through Eq.~\eqref{eq:sch-single-log} gives $b_{4L}=0.002\,510\,46(18)$. In the continuum fits of Eq.~\eqref{eq:sch-continuum-fit} we use the central value of $b_{\rm fin}$. The spectra used for the response and the critical mass overlap. To assess the effect of the response uncertainty separately, we shift $b_{\rm fin}$ by $\pm3.0\times10^{-6}$ and repeat the spacing fits. The fitted $c_0$ changes by less than $1.2\times10^{-12}$, below $1\%$ of its fit uncertainty.

\subsection{Staggered critical mass from finite-chain spectra}\label{sec:prd-methods-mass}
\textit{Boundary conditions and spectrum.} We work in the neutral sector on open chains with even $N$ and exterior fluxes $L_{-1}=L_{N-1}=0$. A site-dependent rephasing makes the hopping real. Bulk charge conjugation involves a one-site translation, which moves the open boundaries. Consequently the two choices $\theta=\pm\pi$ need separate consideration at finite length. On the neutral staggered interval the continuum boundary matching of Ref.~\cite{OkudaInterval} gives the electric field $3g/4$ at both ends for $\theta=+\pi$ and $-g/4$ for $\theta=-\pi$. We use $\theta=+\pi$ for our determination of the critical mass.

Let $E_j$ be the neutral-sector energies in increasing order, starting with the ground-state energy $E_0$. Write $e_j=E_j/g$ and $u_m=m/g$. With identical fixed boundary conditions at the two ends, the Ising vacuum representation has weights $0,2,3,4,4,5,5,\ldots$~\cite{CardyBoundary,Arguello}. The leading gaps are $\Delta_j=e_j-e_0=\pi v h_j/(gL+\delta_w)$, where $v$ is the velocity and $\delta_w$ accounts for the shift in effective length due to the boundary stress tensor~\cite{LiuBoundaries}. The first two excited states have $h_1=2$ and $h_2=3$, so $\Delta_2/\Delta_1$ tends to $3/2$ at criticality.

\needspace{5\baselineskip}Following Eq.~(21) of Ref.~\cite{Arguello}, we define the three-level pseudocritical mass $m_*(z,N)$ by $\Delta_2/\Delta_1=3/2$ at fixed $z=ga$ and $N$. Since $\Delta_1>0$ on a finite chain, we can solve the equivalent equation
\begin{equation}
 \mathcal G=\Delta_2-\tfrac32\Delta_1=0. \label{eq:sch-three-level}
\end{equation}
We solve for $u_m=m/g$ by Newton's method. At each iteration we replace $u_m$ by $u_m-\mathcal G/(\partial\mathcal G/\partial u_m)$, evaluating the derivative at fixed $z,N$ from $\partial e_j/\partial u_m=\langle j|\sum_n(-1)^n s_n|j\rangle$. At $z=0.04$ we find $m_*/g=0.332\,230\,397\,12$ for $N=1000$ and $0.333\,397\,709\,30$ for $N=2000$. The infinite-length intercept is $0.333\,566\,376\,36$.

The boundary displacement $\delta_w$ cancels from $\Delta_2/\Delta_1$ to leading order. At the infinite-chain critical mass, operators of scaling dimension four acting in the interior of the chain give corrections of order $L^{-3}$ to gaps of order $L^{-1}$. The finite-chain ratio therefore differs from $3/2$ by a term of order $(gL)^{-2}$. Varying the fermion mass changes the ratio in proportion to $(u_m-u_{\rm c})gL$ because the Ising thermal exponent is $1/\nu=1$. Restoring the ratio to $3/2$ thus requires a shift $m_*/g-u_{\rm c}(z)$ of order $(gL)^{-3}$.

\textit{Extrapolation in length.} Write $\ell=gL=Nz_i$, denoted by $u$ in Appendix~\ref{app:prd-schwinger-length}. We start with eight lengths at each of thirteen spacings. We add $N=5000$ at $z=0.04$, $N=3332$ at $z=0.075$ and $N=1752,2000$ at $z=0.1$. We also include $N=700,800,1000$ at $z=0.25$ and $N=500,624$ at $z=0.4$. These nine additional roots extend the range from $\ell\simeq150$ to as much as 250.

We fit the 76 three-level roots at the nine spacings $z_i\le0.2$ simultaneously. Each spacing has its own infinite-chain mass ratio $u_{\rm c}(z_i)$. We use a common lower cut on $\ell$ and a common highest power $p_{\max}$ in
\begin{equation}
 f_i(\ell)=u_{\rm c}(z_i)+B_4(z_i)\frac{\ln(\ell/50)}{\ell^4}
       +\sum_{p=3}^{p_{\max}}\frac{A_p(z_i)}{\ell^p}.\label{eq:length-form}
\end{equation}
Let $y_{ij}=m_*(z_i,N_{ij})/g$ be the pseudocritical mass ratio on the chain of length $\ell_{ij}=N_{ij}z_i$, with numerical uncertainty $\sigma_{ij}$. For each choice of fit range and powers we minimize
\begin{equation}
 \chi^2_{\rm length}=\sum_{i=1}^{9}\sum_{j\in J_i}
       \frac{\bigl[y_{ij}-f_i(\ell_{ij})\bigr]^2}{\sigma_{ij}^2},
 \label{eq:sch-length-chi2}
\end{equation}
where the inner sum includes the lengths retained at spacing $z_i$. We fix $B_4(z_i)$ from the combined analysis of three- and seven-level pseudocritical masses below. For each power $p$ we represent $A_p$ at spacings $z_i\le z_{\rm sh}$ by a common polynomial $A_p(z_i)=\sum_{k=0}^{d_A}a_{pk}(z_i/0.1)^k$. For instance, changing $a_{30}$ changes the $\ell^{-3}$ correction at every spacing up to $z_{\rm sh}$. For $z_i>z_{\rm sh}$ each $A_p(z_i)$ varies independently. At $z_{\rm sh}=0$ no amplitudes are shared. At $z_{\rm sh}>0$ the shared coefficients correlate the fitted intercepts. We carry the full covariance into the subsequent continuum fit in Eq.~\eqref{eq:sch-continuum-fit}.

\textit{Determining the logarithm from seven levels.} The three-level pseudocritical masses alone do not reliably distinguish a logarithm from the neighboring powers of $1/\ell$. We obtain a second finite-chain estimator of the infinite-chain critical mass whose leading correction is tied to this logarithm. At each $z$ and $N$ we define $m_7(z,N)$ by the gap condition
\begin{equation}
 80\Delta_2(m_7)-\tfrac{15}{2}[\Delta_3(m_7)+\Delta_4(m_7)]-4[\Delta_5(m_7)+\Delta_6(m_7)]=70\Delta_1(m_7).
\end{equation}
Dividing by $\Delta_1$ gives a weighted sum of gap ratios. Appendix~\ref{app:prd-schwinger-length} shows that the $\ell^{-2}$ corrections cancel in this sum and that the logarithmic correction of order $\ell^{-3}\ln\ell$ cancels with the same weights. Since the sum changes in proportion to $\ell\,\delta(m/g)$ near criticality, these cancellations remove the $\ell^{-3}$ and $\ell^{-4}\ln\ell$ terms in $m_7/g$, leaving $m_7/g=u_{\rm c}(z)+A_{\rm seven}(z)/\ell^4+\cdots$.

The two conditions give the same infinite-chain intercept. Equation~\eqref{eq:prd-sch-gap-log-ratio} fixes $B_4(z)=-(900/4169)A_{\rm seven}(z)$. We have 36 seven-level roots at $z=0.075,0.1,0.25,0.4,0.5$. A joint fit of both conditions at each of these five spacings followed by a fit proportional to $z^2$ gave $A_{\rm seven}(z)=(184.3\pm3.5)z^2$ in the original calibration. We keep its central value in Eq.~\eqref{eq:length-form}. Repeating the calibration with the longer chains and the tighter DMRG thresholds gives $(184.6\pm2.3)z^2$. Using the latter coefficient or either endpoint shifts $c_0$ by less than $8\times10^{-13}$. Setting $B_4$ to zero wherever we use the calibration raises $c_0$ by $0.78\times10^{-10}$.

We analyze each of the four coarser spacings separately, using 37 three-level roots in total. At $z=0.25,0.4,0.5$ we include the seven-level roots in the same fit, with a common intercept and the relation between $B_4$ and $A_{\rm seven}$ above. The seven-level series starts at $\ell^{-4}$ and ends at $\ell^{-6}$ or $\ell^{-7}$. At $z=0.3$ we use the calibrated $B_4$. We average fits in $\ell$ and in the displaced length $\ell+\delta_w$, with $\delta_w$ obtained from the gaps.

\textit{Fit variants and numerical uncertainties.} We vary $p_{\max}=5,6,7$ and impose $\ell\ge\ell_{\min}-1$ for $\ell_{\min}=30,40,50$ to allow for rounding the site count. In the joint fits we take $z_{\rm sh}=0,0.1,0.125,0.15,0.2$. For $z_{\rm sh}>0$ we vary the polynomial degree $d_A$ from two to five, requiring at least $d_A+3$ spacings in the shared range. For $A_3$ we use either all powers or only even powers. For both data sets (72 and 76 fine roots), 117 of the 207 candidates exceed $\chi^2/{\rm dof}=2$. The same 90 models pass the selection of Sec.~\ref{sec:prd-fit-average} in both cases. On the 76 roots the median $\chi^2/{\rm dof}$ of the retained fits is $0.34$. The six fits without shared amplitudes carry a combined weight of $8.4\times10^{-6}$. Thus the average relies almost entirely on fits that share polynomial amplitudes over part of the spacing range.

We use a discarded-weight threshold of $10^{-12}$ for the three-level roots. At $z=0.04$, $0.05$ and $0.075$ we tighten it to $10^{-14}$ for all 26 roots, including the two additional long chains. We assign $4\times10^{-9}$ at $z=0.03$, extrapolating the largest changes at $0.04$ and $0.05$ by a power law. We assign $10^{-10}$ to the other 105 three-level roots and $3\times10^{-10}$ to the seven-level roots. These assignments set the scale of the errors in the fit. They are not upper bounds. We treat distinct roots as uncorrelated in the reference fit.

At $0.1\le z\le0.2$ we checked 11 of 42 three-level roots at $10^{-14}$, seven at $0.1$, three at $0.125$ and one at $0.2$. At $z=0.1$, $N=1500$, the root changed from $0.333\,586\,908\,186\,18$ to $0.333\,586\,908\,026\,18$. This shifts $c_0$ by $+2.95\times10^{-11}$. The largest absolute change in the other ten roots was $7.2\times10^{-11}$. At $z=0.2$, $N=752$, the root changed from $0.333\,747\,965\,504\,27$ to $0.333\,747\,965\,478\,47$, shifting $c_0$ by $+5.5\times10^{-12}$. The 31 unchecked roots in this interval include $N=1252,1752,2000$ at $z=0.1$.

At $z=0.075$, tightening the threshold from $10^{-14}$ to $10^{-15}$ shifts the root by $-4.2\times10^{-12}$ at $N=2000$ and $-2.03\times10^{-12}$ at $N=3332$. The 19 checks at coarser spacings include all five additional coarse chains. If we replace all 32 checked roots and quadruple the errors at $z=0.1$, $N=1752,2000$, the net shift is $-3.8\times10^{-11}$.

The correlation tests in Table~\ref{tab:root-sensitivity} keep the diagonal variances fixed and assign a common correlation to every pair of distinct roots at the same fine spacing. For the drift tests we add $\pm\sigma_i\min(1,gL_i/200)$ to each of the 76 fine roots, with the same sign throughout.

For length fit $k$, let $\boldsymbol u_k$ be its nine intercepts and $V_k$ their covariance from weighted least squares. With the normalized fit weights $p_k$ of Sec.~\ref{sec:prd-fit-average} and $\bar{\boldsymbol u}=\sum_k p_k\boldsymbol u_k$, the covariance passed to the spacing fit is
\begin{equation}
 V=\sum_k p_k\left[V_k+(\boldsymbol u_k-\bar{\boldsymbol u})
                 (\boldsymbol u_k-\bar{\boldsymbol u})^{\mathsf T}\right].
\end{equation}
The common order and cut correlate the intercepts through the second term even for independent amplitudes. We combine this covariance with the four coarse variances to obtain the inputs in Table~\ref{tab:mass-inputs}.

\begin{figure}[htbp]
\centering
\includegraphics[width=.97\linewidth]{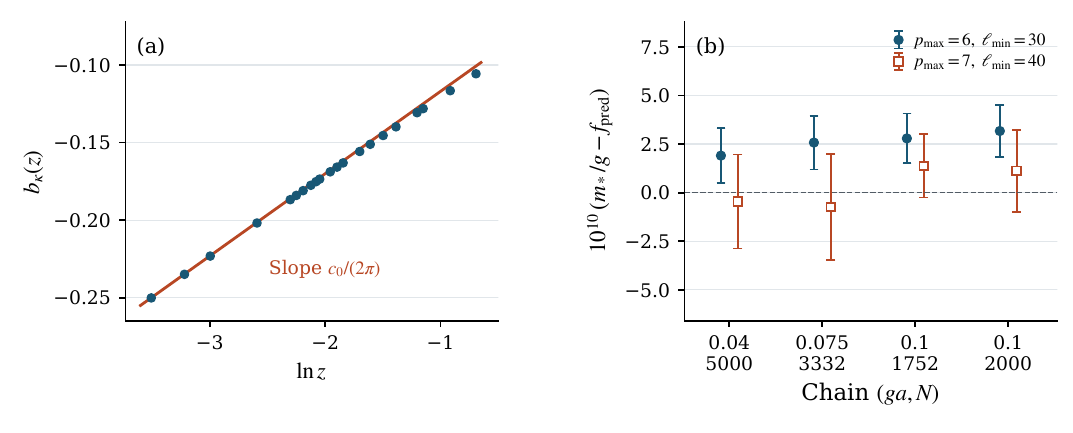}
\caption{(a) Density response of the staggered critical mass. The line is $b_{\rm fin}+[c_0/(2\pi)]\ln z$. The errors are smaller than the symbols. (b) Measured three-level roots minus predictions from shorter chains. The first two predictions were made in advance and the last two retrospectively. For each order and cut we average over amplitude models. The bars combine prediction and measurement errors. The predictions are correlated.}
\label{fig:response-length}
\end{figure}

\textit{Predictions for longer chains.} Before computing the roots at $(z,N)=(0.04,5000)$ and $(0.075,3332)$ we averaged the predictions of Eq.~\eqref{eq:length-form} over the 90 models retained on the original 72 fine-lattice roots. The predictions were $0.333\,555\,584\,332\,894$ and $0.333\,583\,115\,944\,240$. The measured values $0.333\,555\,584\,514\,440$ and $0.333\,583\,116\,188\,917$ lie higher by $1.82$ and $2.45$ in units of $10^{-10}$. For the two longer chains at $z=0.1$ the analogous differences are $+2.74$ and $+3.11$. This last comparison is retrospective. Figure~\ref{fig:response-length} shows how the predictions depend on the order and the cut. With residual vector $r$ and covariance $C$ including both prediction and measurement errors, $r^{\mathsf T}C^{-1}r$ is $4.07$ for the two advance predictions and $8.71$ for all four. We use this statistic to compare fits, without assigning a sampling probability. All four measurements enter the final fit and hence provide no independent test of the updated weights.

Using the present 76 fine roots, we predict $m_*/g=0.333\,563\,181\,48(14)$ and $0.333\,565\,029\,26(16)$ at $z=0.04$ for $N=7500$ and $10000$, respectively. At $z=0.075$ we predict $0.333\,585\,455\,49(10)$ and $0.333\,587\,306\,15(12)$ for $N=4000$ and $5332$. The uncertainties include the spread among length models. The Zenodo archive~\cite{AnalysisArchive} gives the joint prediction covariance for each order and cut and for the weighted average. To test these predictions one must add the covariance of the new measurements.

\textit{Sensitivity to the length model.} Table~\ref{tab:length-models} separates two tests. First we pass each length model's intercepts and covariance through the continuum fits and take the arithmetic mean of the resulting shifts within each group. Second we average the length fits within a group, propagate the covariance above, and then repeat the continuum fits. The two procedures can differ because the covariance affects the continuum fit and its selection.

\begin{table}[htbp]
\centering
\caption{Length fits grouped by highest inverse power and lower cut. Weights use all 76 fine roots. Predictions use the original 72. We give $r^{\mathsf T}C^{-1}r$ for the two advance predictions ($\chi^2_{\rm pair}$) and for all four comparisons ($\chi^2_{\rm four}$). The last columns give the mean shift of the $n$ individual models admitting a continuum fit and the shift with conditional uncertainty after averaging within the group. Shifts from Eq.~\eqref{eq:sch-bulk-result} are in units of $10^{-10}$.}
\label{tab:length-models}
\begin{tabular}{@{}r@{\quad}r@{\quad}r@{\quad}r@{\quad}r@{\quad}r@{\quad}r@{\quad}r@{}}
\toprule
$p_{\max}$ & $\ell_{\min}$ & Weight (\%) & $\chi^2_{\rm pair}$ & $\chi^2_{\rm four}$ & $n$ & Individual & Grouped \\
\midrule
6 & 30 & 25.474 & 5.39 & 10.73 & 9 & $-2.11$ & $-2.12\pm1.03$\\
6 & 40 & 3.563 & 1.44 & 4.86 & 16 & $-0.66$ & $-0.02\pm1.59$\\
6 & 50 & 0.017 & 0.01 & 1.13 & 17 & $+1.00$ & $+2.27\pm1.97$\\
7 & 30 & 70.465 & 0.76 & 3.45 & 11 & $0.00$ & $+0.80\pm1.82$\\
7 & 40 & 0.478 & 0.09 & 1.13 & 17 & $+1.93$ & $+3.21\pm1.75$\\
7 & 50 & 0.002 & 0.21 & 0.52 & 17 & $+0.76$ & $+1.96\pm2.80$\\
\bottomrule
\end{tabular}
\end{table}

With the original lengths the $p_{\max}=6$, $\ell_{\min}=30$ group carried $89.9\%$ of the weight. This group gives the largest residual statistic for the four longer chains, $10.73$, compared with $3.45$ at seventh order with the same cut. For the two advance predictions alone the corresponding values are $5.39$ and $0.76$. The weight of the sixth-order group at this cut falls to $25.5\%$ when we include the four measurements. The standard deviation of the 87 individual continuum estimates decreases from $3.08$ to $1.60$ in units of $10^{-10}$. Giving all 90 length models equal weights before the continuum fit changes $0.333\,557\,413\,16(66)$ on the original chains to $0.333\,557\,413\,26(21)$ on the extended set.

The range of individual estimates depends strongly on the allowed orders and cuts. Extending the candidates to include $p_{\max}=8$ and $\ell_{\min}=60$ gives $0.333\,557\,413\,16(18)$, a weighted shift of $+0.41\times10^{-10}$. Of 154 retained length models, 150 admit a continuum fit. Their shifts relative to Eq.~\eqref{eq:sch-bulk-result} range from $-79.21$ to $+4.64$ in units of $10^{-10}$. The lowest estimate comes from an eighth-order fit starting near $gL=60$. Its own fit uncertainty is $92.09$ in these units and its length weight is $1.7\times10^{-13}$. Thus a poorly constrained fit can set an extreme of the range while having negligible effect on the weighted estimate.

We reject length fits when the condition number of the weighted design matrix with unit column norms exceeds $10^{13}$. Raising this limit to $10^{14}$ admits one more eighth-order fit with $\ell_{\min}=60$. Its condition number is $5.93\times10^{13}$ and its weight is $5.7\times10^{-14}$. The counts rise to 155 and 151, with no change in the weighted estimate or the extremes at the precision quoted above.

\textit{Comparison with a published finite-chain result.} At $z=1/\sqrt{50}$ and $N=200$ we obtain $m_*/g=0.329\,926\,85$. The neutral gaps in units of $g$ are $0.231\,058\,41$ and $0.346\,587\,61$. The polynomial for the same gap-ratio criterion in Fig.~5 of Arguello Cruz \textit{et al.}~\cite{Arguello} gives $0.333\,504$. Our roots lie below the polynomial by $1.04\times10^{-3}$ at $N=300$, $2.21\times10^{-4}$ at $N=500$ and $2.69\times10^{-5}$ at $N=1000$. Over this range the difference falls approximately as $N^{-3}$. An unweighted fit of our eight roots at $N=300,400,\ldots,1000$ to $a_0+a_3/N^3+a_4/N^4+a_5/N^5$ gives $a_3=-3.086\times10^4$, about eight times the coefficient $-3985$ in the published polynomial. The latter also contains an $N^{-2}$ term, so this comparison describes only the fitted range.

The conversion $z/8=0.01768$ between bare and shifted mass cannot explain this length dependence. Changing to $\theta=-\pi$ gives $0.335\,740\,28$ at $N=200$ and $0.333\,652\,37$ at $N=1000$, also different from the polynomial. A comparison of the individual energy levels in the two calculations is still needed to identify the origin of the discrepancy.

Our joint length fit gives $0.333\,666\,749\,1$ at this spacing, $2.5\times10^{-7}$ below the intercept $0.333\,667\,0$ of the published polynomial. Our analysis uses $N=300,400,\ldots,1000$ here and excludes $N=200$. Removing the entire spacing and repeating both extrapolations gives $c_0=0.333\,557\,413\,15(16)$, a change of $+2.6\times10^{-11}$ at fixed $B_4$ and $b_{\rm fin}$.

\textit{Infinite-chain check.} We optimize the ground state of the infinite staggered Schwinger chain with the variational uniform matrix product state (VUMPS) algorithm~\cite{VUMPS}. We then compute excitation energies with the quasiparticle ansatz~\cite{HaegemanExc}. Dempsey \textit{et al.}~\cite{DempseyCollider} used this ansatz to compute the kink mass in the broken phase and extrapolated it to the continuum. At each fixed spacing we fit the particle gap in the symmetric phase and the negative of the kink gap in the broken phase as a function of $m/g$. Their common zero gives an independent estimate of $u_{\rm c}(z)$. For example, at $z=0.04$ this gives $0.333\,566\,58(29)$, compared with $0.333\,566\,376\,36$ from the length extrapolation. At all 12 common spacings the two estimates agree within the assigned infinite-chain uncertainties. We compare \texttt{staggered\_vumps.csv} of Ref.~\cite{AnalysisArchive} with Table~\ref{tab:mass-inputs}.

\begin{table}[htbp]
\centering
\caption{Staggered critical mass ratios after the length extrapolation. We retain extra digits to allow the subtractions in Fig.~\ref{fig:logs}. The last column gives the square roots of the diagonal elements of the covariance matrix in units of $10^{-10}$.}
\label{tab:mass-inputs}
\begin{tabular}{@{}r@{\hspace{1.8em}}r@{\hspace{1.8em}}r@{}}
\toprule
$z$ & $u_{\rm c}(z)$ & $10^{10}\sigma$\\
\midrule
$0.030$ & $0.333\,562\,466\,453$ & $15.28$\\
$0.040$ & $0.333\,566\,376\,357$ & $1.84$\\
$0.050$ & $0.333\,571\,385\,571$ & $1.97$\\
$0.075$ & $0.333\,588\,657\,270$ & $1.35$\\
$0.100$ & $0.333\,612\,610\,084$ & $1.72$\\
$0.125$ & $0.333\,643\,142\,990$ & $1.89$\\
$1/\sqrt{50}$ & $0.333\,666\,749\,115$ & $2.39$\\
$0.150$ & $0.333\,680\,197\,768$ & $3.33$\\
$0.200$ & $0.333\,773\,904\,083$ & $3.15$\\
$0.250$ & $0.333\,894\,395\,922$ & $1.77$\\
$0.300$ & $0.334\,043\,421\,679$ & $5.30$\\
$0.400$ & $0.334\,440\,030\,209$ & $1.74$\\
$0.500$ & $0.335\,001\,685\,676$ & $5.56$\\
\bottomrule
\end{tabular}
\end{table}

\textit{Continuum extrapolation.} We combine the nine estimates of $u_{\rm c}(z)$ and their covariance with four estimates from separate length fits at coarser spacings. Let $n_b$ count the powers $z^4,z^6,\ldots$ with freely fitted coefficients. For each upper limit $z_{\max}=0.25,0.30,0.40,0.50$ we fit the correlated data to
\begin{equation}
 u_{\rm c}(z)=c_0+\left(\frac{c_0^3}{16}+\frac{c_0}{32\pi}\right)z^2
 -\frac{3c_0}{64\pi^2}z^4\ln^2 z+b_{4L}z^4\ln z
 +\sum_{j=0}^{n_b-1} b_{4+2j}z^{4+2j},\qquad n_b=0,\ldots,5 .
 \label{eq:sch-continuum-fit}
\end{equation}
At the fitted $c_0$ the coefficient of $z^2$ is $0.005\,637\,443\,2$. Freeing $c_2$ while retaining the two logarithmic relations gives $c_0=0.333\,557\,412\,90(28)$ and $c_2=0.005\,637\,54(12)$. With $c_2$ and $b_{4L}$ both free, we find $c_2=0.005\,637\,53(53)$ and $c_0=0.333\,557\,412\,86(55)$. Table~\ref{tab:prd-coefficient-tests} summarizes the coefficient tests.

\begin{table}[!t]
\centering
\caption{Constraints on the critical masses for staggered and Wilson fermions, with $z=ga$. For each test we use the same data in the constrained and unconstrained fits.}
\label{tab:prd-coefficient-tests}
\begin{tabular}{@{}p{.18\linewidth}@{\hspace{1.45em}}p{.33\linewidth}@{\hspace{1.45em}}p{.41\linewidth}@{}}
\toprule
Term & \raggedright Constraint or fit parameter & \raggedright Numerical test or sensitivity\tabularnewline
\midrule
Staggered $c_0$ & \raggedright Fitted continuum intercept & \raggedright With $c_2,b_{4L}$ free, $0.333\,557\,412\,86(55)$. Fitting the $z^4\ln^2 z$ and $z^2\ln z$ coefficients as well gives $0.333\,557\,414\,5(42)$.\tabularnewline
$c_2z^2$ & \raggedright $c_2=c_0^3/16+c_0/(32\pi)$ from bulk matching & \raggedright Free fit $0.005\,637\,54(12)$ with both fourth-order logarithmic coefficients constrained.\tabularnewline
$z^4\ln^2 z$ & \raggedright Coefficient $-3c_0/(64\pi^2)$ from matching & \raggedright Free fit $-0.001\,579\,1(69)$ with $c_2$ and $b_{4L}$ constrained, compared with $-0.001\,584\,21$.\tabularnewline
$b_{4L}z^4\ln z$ & \raggedright Matching and measured $b_{\rm fin}$ in Eq.~\eqref{eq:sch-single-log} & \raggedright Free staggered fit $b_{4L}=0.002\,483(39)$ with $c_2$ constrained, compared with $0.002\,510\,46(18)$. Wilson $w_1$ tests $b_{\rm fin}$ at fixed $c_0$ (Sec.~\ref{sec:inverse}).\tabularnewline
$z^4,z^6,\ldots$ & \raggedright Finite coefficients fitted when retained & \raggedright Adding sixth-order logarithms shifts $c_0$ by $-1.12\times10^{-10}$.\tabularnewline
\midrule
Wilson $z\ln z$ & \raggedright $r/(4\pi)$ from matching & \raggedright Free fit $0.0793(5)$ at $r=1$, compared with $0.07958$.\tabularnewline
$w_1z$ & \raggedright Matching and staggered $b_{\rm fin}$ in Eq.~\eqref{eq:wilson-coefficients} & \raggedright Wilson fit $-0.123\,040(46)$ at $r=1$, compared with $-0.123\,093(5)$.\tabularnewline
$w_{2L}z^2\ln z$ & \raggedright Single hard logarithm from one-loop matching & \raggedright At $r=2$, in units of $c_0/(32\pi)$, the fits give $-7.5\pm1.3$ with $w_1$ fixed and $-11.8\pm1.5$ with $w_1$ free, compared with $-8$.\tabularnewline
$w_2 z^2$ & \raggedright Matching and one fitted continuum response in Eq.~\eqref{eq:wilson-finite-quadratic} & \raggedright A joint fit at $r=0.5,1,2$ gives $w_2(1)=-0.01949(16)$ for the reference remainder. Fits at $r=1$ alone give $-0.0214(18)$.\tabularnewline
\bottomrule
\end{tabular}
\end{table}

Let $r_i$ be $u_{\rm c}(z_i)$ minus the value of Eq.~\eqref{eq:sch-continuum-fit}. We factor the covariance matrix of the retained $u_{\rm c}(z_i)$ as $C=L_C L_C^{\mathsf T}$ with $L_C$ lower triangular (Cholesky factorization)~\cite{ColesGLS}. We solve $L_C\boldsymbol s=\boldsymbol r$. This step transforms the assigned covariance to the identity and reduces to $s_i=r_i/\sqrt{C_{ii}}$ for diagonal $C$. We minimize
\begin{equation}
 \chi^2_{\rm spacing}=\sum_i s_i^2=\boldsymbol r^{\mathsf T}C^{-1}\boldsymbol r.
 \label{eq:sch-spacing-chi2}
\end{equation}
Equation~\eqref{eq:sch-single-log} fixes $b_{4L}$. We iteratively linearize $c_2(c_0)$ and $b_{4L}(c_0,b_{\rm fin})$ until $c_0$ stabilizes at the quoted precision. Of 24 fits, 10 have positive residual degrees of freedom and $\chi^2/{\rm dof}\le2$. We average these intercepts using the weights of Sec.~\ref{sec:prd-fit-average}.

\textit{Polynomial fits.} As a check we fit $c_2$ independently of $c_0$ and fit the critical masses in Table~\ref{tab:mass-inputs} to $\sum_{i=0}^j c_{2i} z^{2i}$. For the second fit in each pair we add the known function $z^4P(z)$ of Eq.~\eqref{eq:staggered-remainder}.

\begin{table}[htbp]
\centering
\caption{Reduced $\chi^2$ for fits to the staggered critical masses with $c_2$ free. Each pair uses the same $n$ points, covariance and $n-j-1$ residual degrees of freedom.}
\label{tab:poly}
\small
\setlength{\tabcolsep}{4pt}
\begin{tabular}{rclrrrrrr}
\toprule
$z_{\max}$ & $n$ & Terms & $j=1$ & 2 & 3 & 4 & 5 & 6\\
\midrule
0.5 & 13 & Polynomial & $1.30\times10^{9}$ & $1.37\times10^{8}$ & $5.19\times10^{6}$ & $3.14\times10^{5}$ & $4.40\times10^{4}$ & $7.29\times10^{3}$\\
 &  & With logs & $2.37\times10^{9}$ & $5.76\times10^{6}$ & $3.25\times10^{4}$ & $23.6$ & $1$ & $0.504$\\
\midrule
0.4 & 12 & Polynomial & $1.89\times10^{8}$ & $1.58\times10^{7}$ & $7.77\times10^{5}$ & $7.12\times10^{4}$ & $9.80\times10^{3}$ & $691$\\
 &  & With logs & $8.60\times10^{8}$ & $3.03\times10^{5}$ & $1.09\times10^{3}$ & $2.15$ & $0.55$ & $0.419$\\
\midrule
0.3 & 11 & Polynomial & $4.38\times10^{6}$ & $4.23\times10^{6}$ & $1.66\times10^{5}$ & $1.56\times10^{4}$ & $961$ & $145$\\
 &  & With logs & $2.83\times10^{7}$ & $4.39\times10^{4}$ & $52.9$ & $0.7$ & $0.394$ & $0.183$\\
\midrule
0.25 & 10 & Polynomial & $4.62\times10^{6}$ & $1.04\times10^{6}$ & $3.69\times10^{4}$ & $1.76\times10^{3}$ & $257$ & $85.8$\\
 &  & With logs & $1.25\times10^{7}$ & $5.59\times10^{3}$ & $4.1$ & $0.338$ & $0.205$ & $0.235$\\
\bottomrule
\end{tabular}
\end{table}
The difference in Table~\ref{tab:poly} persists if we triple all assigned errors while keeping correlations fixed. The reduced $\chi^2$ values then decrease by a factor of nine. All polynomial fits still fail the cut, while twelve fits with logarithms pass.

\begin{table}[htbp]
\centering
\caption{How successive changes affect the continuum fit. The three uncertainty columns give $\sigma_{\rm fit}(c_0)$ in units of $10^{-9}$ with the indicated constraints. All fits retain the double-logarithm relation. The last column gives $c_0$ with both constraints imposed. The first five rows use the original chain lengths. The last adds nine longer chains.}
\label{tab:precision-breakdown}
\small
\setlength{\tabcolsep}{5pt}
\begin{tabular}{@{}lrrrr@{}}
\toprule
 & \multicolumn{3}{c}{Constraints on $c_2$ and $b_{4L}$} & Both imposed\\
\cmidrule(l){2-4}
Data and length extrapolation & None & $c_2$ only & Both & $c_0$\\
\midrule
Nine spacings $z\geq0.1$, separate fits & 8.60 & 1.71 & 0.950 & 0.333\,557\,413\,60\\
Add four finer spacings & 4.59 & 1.28 & 0.671 & 0.333\,557\,413\,38\\
Tighten threshold and errors on 24 chains & 0.975 & 0.329 & 0.220 & 0.333\,557\,413\,03\\
Use common cut and $p_{\max}$ & 0.674 & 0.186 & 0.127 & 0.333\,557\,412\,87\\
Allow shared amplitudes & 0.368 & 0.167 & 0.124 & 0.333\,557\,412\,91\\
Add nine longer chains & 0.555 & 0.209 & 0.160 & 0.333\,557\,413\,12\\
\bottomrule
\end{tabular}
\end{table}

\textit{Precision of the finite-chain calculation.} The first two rows of Table~\ref{tab:precision-breakdown} use a discarded-weight threshold of $10^{-12}$. The third changes both the computed roots and the assigned errors at $z=0.04,0.05,0.075$. The errors at those spacings change from $(20,5,4)\times10^{-10}$, respectively, to $10^{-10}$. Thus the decrease from $0.671$ to $0.220$ in the third uncertainty column cannot be attributed solely to more accurate roots. The first three rows use separate length fits. The next two change the analysis of the same data, first imposing common cuts and orders, then allowing shared amplitudes. The last row adds measurements. These comparisons depend on the order of the changes.

Although the longer chains reduce the unweighted dispersion of the individual estimates, they redistribute weight across the length models. The weighted contribution of the length-model spread to the error of $c_0$ increases from $0.57$ to $0.82$ in units of $10^{-10}$. The corresponding spread among continuum fits increases from $0.35$ to $0.75$. We include each source of variation once in the conditional fit uncertainty.

\begin{samepage}
\textit{Sensitivity to the continuum fit form.} For the following comparison we keep the same thirteen infinite-chain critical masses and their covariance matrix fixed. Starting from Eq.~\eqref{eq:sch-continuum-fit}, we add the fit parameters listed below, retaining those added in preceding rows. We repeat the selection and averaging over $z_{\max}$ and $n_b$ each time.
\begin{center}
\setlength{\tabcolsep}{8pt}
\begin{tabular}{@{}lrrr@{}}
\toprule
Cumulative changes & $\sigma(c_0)/10^{-9}$ & Ratio to matched & Retained \\
\midrule
Matched fit & 0.160 & 1 & 10/24 \\
Free $c_2$ and $b_{4L}$ & 0.555 & 3.47 & 13/24 \\
Allow $z^2\ln z$ & 1.91 & 11.9 & 15/24 \\
Free the coefficient of $z^4\ln^2 z$ & 4.20 & 26.3 & 17/23 \\
Also allow $z$ & 45.3 & 283 & 15/21 \\
Also allow $z^3$ & 117 & 728 & 14/18 \\
\bottomrule
\end{tabular}
\end{center}
\end{samepage}
The higher-order columns become nearly linearly dependent on narrow spacing intervals. We evaluated these comparisons with 50-digit arithmetic and checked the matched and even-power results with a centered QR fit. The extra arithmetic precision stabilizes the linear algebra without increasing the precision of the input masses.

To test for individual terms absent from the predicted expansion, we add one term at a time to Eq.~\eqref{eq:sch-continuum-fit}, imposing all matching relations. The fitted coefficients of $z$, $z^3$, $z^5$ and $z^2\ln z$ are $(8.5\pm9.9)\times10^{-9}$, $(2.1\pm2.7)\times10^{-6}$, $(-5.3\pm8.3)\times10^{-4}$ and $(-3.6\pm4.2)\times10^{-8}$, respectively. Each is consistent with zero.

\textit{Weights and higher orders.} The propagated uncertainty from the thirteen inputs is $1.41\times10^{-10}$. Giving the ten retained continuum fits equal weights gives $0.333\,557\,413\,14(16)$. Adding $z^6(\ln z)^p$ with independent coefficients for $p=1,2,3$ lowers $c_0$ by $1.12\times10^{-10}$ and increases its fit uncertainty to $2.49\times10^{-10}$.

\textit{Dependence on the data set.} Increasing the upper length cut from $gL=100$ to 120 on the nine finest lattices increases the number of retained length fits from 41 to 52. The propagated uncertainty rises from $4.17$ to $5.42$ and the spread among continuum fits from $1.61$ to $2.13$ in units of $10^{-10}$. The central values differ by only $0.06$ in these units.

With all lengths we also repeat the joint length analysis on the extended set of 21 spacings. Restricting the subsequent continuum fit to the original thirteen gives $0.333\,557\,413\,33(16)$. Using all 21 gives $0.333\,557\,413\,37(14)$. Of the total shift of $+2.45\times10^{-10}$ in Table~\ref{tab:sch-grid}, $+2.11\times10^{-10}$ therefore enters through the length fits and their covariance.

\FloatBarrier

\needspace{9\baselineskip}


\begin{thebibliography}{99}
\makeatletter
\let\auto@bib@innerbib\@empty
\makeatother
\widowpenalty=10000
\linespread{0.97}\selectfont

\bibitem{Schwinger} J. Schwinger, Gauge invariance and mass. II, \href{https://doi.org/10.1103/PhysRev.128.2425}{Phys. Rev. \textbf{128}, 2425 (1962)}.

\bibitem{CJS} S. Coleman, R. Jackiw, and L. Susskind, Charge shielding and quark confinement in the massive Schwinger model, \href{https://doi.org/10.1016/0003-4916(75)90212-2}{Ann. Phys. (N.Y.) \textbf{93}, 267 (1975)}.

\bibitem{Coleman} S. Coleman, More about the massive Schwinger model, \href{https://doi.org/10.1016/0003-4916(76)90280-3}{Ann. Phys. (N.Y.) \textbf{101}, 239 (1976)}.

\bibitem{Hamer} C. J. Hamer, J. Kogut, D. P. Crewther, and M. M. Mazzolini, The massive Schwinger model on a lattice: Background field, chiral symmetry and the string tension, \href{https://doi.org/10.1016/0550-3213(82)90229-2}{Nucl. Phys. B \textbf{208}, 413 (1982)}.

\bibitem{Byrnes} T. M. R. Byrnes, P. Sriganesh, R. J. Bursill, and C. J. Hamer, Density matrix renormalization group approach to the massive Schwinger model, \href{https://doi.org/10.1103/PhysRevD.66.013002}{Phys. Rev. D \textbf{66}, 013002 (2002)}.

\bibitem{Arguello} E. Arguello Cruz, G. Tarnopolsky, and Y. Xin, Precision study of the massive Schwinger model near quantum criticality, \href{https://doi.org/10.1103/vf7m-kzk2}{Phys. Rev. D \textbf{112}, 034023 (2025)}.

\bibitem{Fujii} H. Fujii, K. Fujikura, Y. Kikukawa, T. Okuda, and J. W. Pedersen, Critical behavior of the Schwinger model via gauge-invariant variational uniform matrix product states, \href{https://doi.org/10.1103/PhysRevD.111.094505}{Phys. Rev. D \textbf{111}, 094505 (2025)}.

\bibitem{DempseyCollider} R. Dempsey, A.-M. E. Gl\"uck, S. S. Pufu, and B. T. S{\o}gaard, String breaking in a $(1+1)$-dimensional $e^+e^-$ collider, \href{https://arxiv.org/abs/2611.27134}{arXiv:2611.27134 (2026)}.

\bibitem{Okuda} T. Okuda, Critical behavior of the bosonized Schwinger model with uniform matrix product states, \href{https://arxiv.org/abs/2611.16092}{arXiv:2611.16092 (2026)}.

\bibitem{Kokail} C. Kokail \textit{et al.}, Self-verifying variational quantum simulation of lattice models, \href{https://doi.org/10.1038/s41586-019-1177-4}{Nature \textbf{569}, 355 (2019)}.

\bibitem{Dempsey} R. Dempsey, I. R. Klebanov, S. S. Pufu, and B. Zan, Discrete chiral symmetry and mass shift in the lattice Hamiltonian approach to the Schwinger model, \href{https://doi.org/10.1103/PhysRevResearch.4.043133}{Phys. Rev. Research \textbf{4}, 043133 (2022)}.

\bibitem{LudwigUrbach} P. Ludwig and C. Urbach, $O(a)$ in the Hamiltonian formulation of the Schwinger model with staggered fermions, \href{https://arxiv.org/abs/2612.30922}{arXiv:2612.30922 (2026)}.

\bibitem{Symanzik} K. Symanzik, Continuum limit and improved action in lattice theories. I. Principles and $\phi^4$ theory, \href{https://doi.org/10.1016/0550-3213(83)90468-6}{Nucl. Phys. B \textbf{226}, 187 (1983)}.

\bibitem{Ohata} H. Ohata, Phase diagram near the quantum critical point in Schwinger model at $\theta=\pi$: Analogy with quantum Ising chain, \href{https://doi.org/10.1093/ptep/ptad151}{Prog. Theor. Exp. Phys. \textbf{2024}, 013B02 (2024)}.

\bibitem{White} S. R. White, Density matrix formulation for quantum renormalization groups, \href{https://doi.org/10.1103/PhysRevLett.69.2863}{Phys. Rev. Lett. \textbf{69}, 2863 (1992)}.

\bibitem{BNW} J. Balog, F. Niedermayer, and P. Weisz, Logarithmic corrections to $O(a^2)$ lattice artifacts, \href{https://doi.org/10.1016/j.physletb.2009.04.082}{Phys. Lett. B \textbf{676}, 188 (2009)}.

\bibitem{HMS} N. Husung, P. Marquard, and R. Sommer, Asymptotic behavior of cutoff effects in Yang--Mills theory and in Wilson's lattice QCD, \href{https://doi.org/10.1140/epjc/s10052-020-7685-4}{Eur. Phys. J. C \textbf{80}, 200 (2020)}.

\bibitem{SteffensUrbach} F. Steffens and C. Urbach, Symanzik effective Hamiltonian for lattice quantum field theories, \href{https://arxiv.org/abs/2611.12520}{arXiv:2611.12520 (2026)}.

\bibitem{Wegner} F. J. Wegner, Corrections to scaling laws, \href{https://doi.org/10.1103/PhysRevB.5.4529}{Phys. Rev. B \textbf{5}, 4529 (1972)}.

\bibitem{JayNeil} W. I. Jay and E. T. Neil, Bayesian model averaging for analysis of lattice field theory results, \href{https://doi.org/10.1103/PhysRevD.103.114502}{Phys. Rev. D \textbf{103}, 114502 (2021)}.

\bibitem{NeilSitison} E. T. Neil and J. W. Sitison, Model averaging approaches to data subset selection, \href{https://doi.org/10.1103/PhysRevE.108.045308}{Phys. Rev. E \textbf{108}, 045308 (2023)}.

\bibitem{Banks} T. Banks, L. Susskind, and J. Kogut, Strong-coupling calculations of lattice gauge theories: $(1+1)$-dimensional exercises, \href{https://doi.org/10.1103/PhysRevD.13.1043}{Phys. Rev. D \textbf{13}, 1043 (1976)}.

\bibitem{Angelides} T. Angelides, L. Funcke, K. Jansen, and S. K\"uhn, Computing the mass shift of Wilson and staggered fermions in the lattice Schwinger model with matrix product states, \href{https://doi.org/10.1103/PhysRevD.108.014516}{Phys. Rev. D \textbf{108}, 014516 (2023)}.

\bibitem{UrbachWilson} C. Urbach, Automatic $O(a)$ improvement for Wilson twisted mass fermions in the Hamiltonian formulation, \href{https://arxiv.org/abs/2611.16658}{arXiv:2611.16658 (2026)}.

\bibitem{Kenna} R. Kenna, C. Pinto, and J. C. Sexton, The phase diagrams of the Schwinger and Gross--Neveu models with Wilson fermions, \href{https://doi.org/10.1016/S0920-5632(00)91770-5}{Nucl. Phys. B Proc. Suppl. \textbf{83--84}, 667 (2000)}.

\bibitem{ShimizuKuramashi} Y. Shimizu and Y. Kuramashi, Critical behavior of the lattice Schwinger model with a topological term at $\theta=\pi$ using the Grassmann tensor renormalization group, \href{https://doi.org/10.1103/PhysRevD.90.074503}{Phys. Rev. D \textbf{90}, 074503 (2014)}.

\bibitem{AnalysisArchive} T. Okuda, Code and data for ``The critical mass of the Schwinger model with staggered and Wilson fermions'', Zenodo, version 1.0 (2026), \href{https://doi.org/10.5281/zenodo.24210250}{10.5281/zenodo.24210250}.

\bibitem{CardyBoundary} J. L. Cardy, Boundary conditions, fusion rules and the Verlinde formula, \href{https://doi.org/10.1016/0550-3213(89)90521-X}{Nucl. Phys. B \textbf{324}, 581 (1989)}.

\bibitem{LiuBoundaries} Y. Liu, H. Shimizu, A. Ueda, and M. Oshikawa, Finite-size corrections to the energy spectra of gapless one-dimensional systems in the presence of boundaries, \href{https://doi.org/10.21468/SciPostPhys.17.4.099}{SciPost Phys. \textbf{17}, 099 (2024)}.

\bibitem{Berruto} F. Berruto, G. Grignani, G. W. Semenoff, and P. Sodano, Chiral symmetry breaking on the lattice: A study of the strongly coupled lattice Schwinger model, \href{https://doi.org/10.1103/PhysRevD.57.5070}{Phys. Rev. D \textbf{57}, 5070 (1998)}.

\bibitem{BuyensGauge} B. Buyens, J. Haegeman, K. Van Acoleyen, H. Verschelde, and F. Verstraete, Matrix product states for gauge field theories, \href{https://doi.org/10.1103/PhysRevLett.113.091601}{Phys. Rev. Lett. \textbf{113}, 091601 (2014)}.

\bibitem{DempseyTwoFlavor} R. Dempsey, I. R. Klebanov, S. S. Pufu, B. T. S{\o}gaard, and B. Zan, Phase diagram of the two-flavor Schwinger model at zero temperature, \href{https://doi.org/10.1103/PhysRevLett.132.031603}{Phys. Rev. Lett. \textbf{132}, 031603 (2024)}.

\bibitem{Manton} N. S. Manton, The Schwinger model and its axial anomaly, \href{https://doi.org/10.1016/0003-4916(85)90199-X}{Ann. Phys. (N.Y.) \textbf{159}, 220 (1985)}.

\bibitem{OkudaInterval} T. Okuda, Schwinger model on an interval: Analytic results and DMRG, \href{https://doi.org/10.1103/PhysRevD.107.054506}{Phys. Rev. D \textbf{107}, 054506 (2023)}.

\bibitem{Cherman} A. Cherman, T. Jacobson, M. Shifman, M. {\"U}nsal, and A. Vainshtein, Four-fermion deformations of the massless Schwinger model and confinement, \href{https://doi.org/10.1007/JHEP01(2023)087}{J. High Energy Phys. \textbf{01} (2023) 087}.

\bibitem{VUMPS} V. Zauner-Stauber, L. Vanderstraeten, M. T. Fishman, F. Verstraete, and J. Haegeman, Variational optimization algorithms for uniform matrix product states, \href{https://doi.org/10.1103/PhysRevB.97.045145}{Phys. Rev. B \textbf{97}, 045145 (2018)}.

\bibitem{HaegemanExc} J. Haegeman, B. Pirvu, D. J. Weir, J. I. Cirac, T. J. Osborne, H. Verschelde, and F. Verstraete, Variational matrix product ansatz for dispersion relations, \href{https://doi.org/10.1103/PhysRevB.85.100408}{Phys. Rev. B \textbf{85}, 100408(R) (2012)}.

\bibitem{ColesGLS} W. Coles, G. Hobbs, D. J. Champion, R. N. Manchester, and J. P. W. Verbiest, Pulsar timing analysis in the presence of correlated noise, \href{https://doi.org/10.1111/j.1365-2966.2011.19505.x}{Mon. Not. R. Astron. Soc. \textbf{418}, 561 (2011)}, Sec.~2, \href{https://arxiv.org/abs/1107.5366}{arXiv:1107.5366}.

\end{thebibliography}
\end{document}